%% file: paper.tex
\documentclass{aa}

\usepackage{graphicx}
\usepackage{txfonts}
\usepackage{amsmath,amssymb}
\usepackage{float}
\usepackage{tikz}
\usetikzlibrary{shapes.geometric,arrows.meta,positioning,calc}
\usepackage[hidelinks]{hyperref}

\makeatletter

\newcounter{theorem}\newcounter{lemma}\newcounter{corollary}
\newcommand{\aa@thmhead}[3]{\par\addvspace{\medskipamount}\refstepcounter{#1}\noindent\textbf{#2 \csname the#1\endcsname\if\relax\detokenize{#3}\relax\else\ (#3)\fi.}\ \itshape\ignorespaces}
\newenvironment{theorem}[1][]{\aa@thmhead{theorem}{Theorem}{#1}}{\par\addvspace{\medskipamount}}
\newenvironment{lemma}[1][]{\aa@thmhead{lemma}{Lemma}{#1}}{\par\addvspace{\medskipamount}}
\newenvironment{corollary}[1][]{\aa@thmhead{corollary}{Corollary}{#1}}{\par\addvspace{\medskipamount}}
\newenvironment{proof}{\par\addvspace{\smallskipamount}\noindent\textit{Proof.}\ \ignorespaces}{\hfill$\square$\par\addvspace{\medskipamount}}
\makeatother

\newcommand{\avg}[1]{\left\langle #1 \right\rangle}
\newcommand{\dd}{\mathrm{d}}


\begin{document}

\title{A fast elementary series to compute power-law limb-darkened transiting exoplanet light curves}

\author{Michael Hippke\inst{1}
  \and Eric Agol\inst{2}
  \and Ren\'e Heller\inst{3}}

\institute{Sonneberg Observatory, Sternwartestr. 32, 96515 Sonneberg, Germany\\
  \email{michael@hippke.org}
  \and Astronomy Department and Virtual Planetary Laboratory, University of Washington, Seattle, WA 98195, USA\\
  \email{agol@uw.edu}
  \and Max-Planck-Institut f\"ur Sonnensystemforschung, Justus-von-Liebig-Weg 3, 37077 G\"ottingen, Germany\\
  \email{heller@mps.mpg.de}}

\date{Received ; accepted }

\abstract
{Limb-darkened transit light curves are conventionally computed from complete elliptic integrals for the quadratic law or by numerical quadrature for general profiles, with neither approach providing a formal error bound.}
{We aim to evaluate the transit flux rapidly and with a proven error bound for any stellar intensity profile expressible as a linear combination of powers of $\mu=\sqrt{1-r^2}$, including the linear, quadratic, square-root, power-2, and four-parameter laws.}
{When an occulter of radius ratio $p$ lies within the stellar disk at projected separation $z$, we expand the blocked flux in an elementary series whose leading terms recover the small-planet approximation and \texttt{qpower2}: a fractional power of $1-z^2$ multiplying a polynomial in $(1-z^2)^{-1}$ with coefficients that depend solely on $p$. A closed-form upper bound on the truncation error defines the separation cut-off beyond which the evaluation switches to a limb method. Near and across the stellar limb, a hyperbolic substitution related to Bartky's transformation renders the limb integrand analytic in a strip, enabling a fixed-node trapezoid rule that converges exponentially up to both contacts; when a rigorous error bound is required throughout the transit, we instead factor out the contact singularities and expand the exact hypergeometric flux representation in certified piecewise power series about first and second contact. We also derive exact closed-form partial derivatives of the flux with respect to $z$, $p$, and the limb-darkening parameters.}
{At a flux tolerance of $10^{-8}$ under the quadratic law, the interior series covers 96--98\,\% of the transit duration for an Earth-sized planet and 60--77\,\% for a Jupiter-sized planet. Each interior sample requires only one square root, one division, and about 15 multiply--add operations, running twelve times faster than vectorised elliptic integrals. Across the limb, the fixed-node rule achieves $10^{-15}$ accuracy for $p<0.3$, while pairing the interior series with the certified contact expansions guarantees a proven error bound across the entire light curve for $p\le0.2$. For the power-2 law, where \texttt{batman}'s integration errors reach $\sim10^{-6}$, our residuals remain below $3.3\times10^{-10}$. In Markov chain Monte Carlo fits, our code reproduces \texttt{batman}'s posterior distributions while accelerating light-curve evaluation by a factor of 2--3.5 for grazing transits and 4--7 for non-grazing transits.}
{Combining an elementary interior series with a fixed-node limb rule replaces complete elliptic integrals and adaptive numerical quadrature across all power-law limb-darkening profiles, uniting analytical error control with near-machine precision. Open-source Python and Julia implementations are available at \url{https://github.com/hippke/pizzetti}.}


\titlerunning{A fast elementary series for transit flux}
\authorrunning{Hippke et al.}
\maketitle

\section{Introduction} \label{sec:intro}

Consider a limb-darkened star occulted by an opaque circular disk of radius ratio $p$ at a projected centre-to-centre separation $z$, with both quantities measured in units of the stellar radius. \citet{MandelAgol2002} derived closed-form expressions for the transit flux in this geometry under both the quadratic and the four-parameter nonlinear limb-darkening laws. For the quadratic law, their closed form involves complete elliptic integrals of the first, second, and third kind. Subsequent studies have refined and extended this framework: \citet{Pal2008} reorganised the analytic expressions and derived their partial derivatives; \citet{Eastman2013} vectorised the algorithm and stabilised its evaluation near singular geometries; and \citet{Agol2020} reformulated the equations to suppress round-off error while extending them to polynomial limb darkening of arbitrary order. This latter reformulation combines Green's theorem with Bulirsch's general complete elliptic integral \citep{Bulirsch1969}, forming the computational basis for both \texttt{starry} \citep{Luger2019} and the mutual-transit model of \citet{Gordon2022}. Notably, an identical integral arises in solid geometry: $\pi p^2$ times the disk average of $\mu=\sqrt{1-r^2}$ equals half the intersection volume of a unit sphere, with cylindrical coordinate $r$, and a cylinder of radius $p$, a quantity that \citet{LamarcheLeroy1990} likewise evaluated in terms of complete elliptic integrals.

Alternative methods that bypass elliptic integrals fall into three categories: series expansions, precomputed tabulations, and numerical quadrature. Among the series approaches, \citet{Gimenez2006} expanded the fractional loss of light across the full transit in Jacobi polynomials (the $\alpha$-functions of \citealt{Kopal1979}); this expansion converges algebraically and exhibits its largest residuals at internal tangency. Among tabulation approaches, \texttt{PyTransit} \citep{Parviainen2015PyTransit} interpolates either the Gim\'enez series or the Mandel--Agol terms across precomputed grids, whereas \texttt{RoadRunner} \citep{Parviainen2020RoadRunner} tabulates the mean occulted intensity as a function of radius ratio and interpolates linearly in $z$. Among numerical integration schemes, \texttt{batman} \citep{Kreidberg2015batman} sums concentric annuli with an adaptive radial step for nonlinear laws; \citet{Short2018,Short2020ATM} and \texttt{jaxoplanet} \citep{jaxoplanet2024} apply Gauss--Legendre quadrature to the Green's-theorem line integral along the boundary of the occulter; and \citet{AbubekerovGostev2013} and \citet{Kjurkchieva2013} reduce the surface integral to one-dimensional quadratures for general limb-darkening profiles. While these techniques attain accuracies between $10^{-4}$ and $10^{-10}$, their precision has been established empirically against reference calculations rather than guaranteed by formal error bounds. A formal bound is important because systematic model errors do not average out like independent photometric noise: they depend deterministically on $z$ and repeat identically in every transit. A coherent error $\delta$ across $N_{\rm s}$ samples with photometric noise $\sigma$ can therefore bias a fitted parameter by up to $\sqrt{N_{\rm s}}\,\delta/\sigma$ times its statistical uncertainty. When observations spanning many transits are combined---for instance, with $\delta/\sigma=10^{-2}$ and $N_{\rm s}=10^4$---this systematic bias reaches the full statistical uncertainty.

Other limb-darkened light-curve computations utilize approximations.  In the small-occulter regime, \citet{MandelAgol2002} approximated the transit flux using the stellar intensity averaged over the annulus $\max(0,z-p)\le r\le \min(1,z+p)$ (the ``small-planet approximation''). Related variants either evaluate the intensity directly at the occulter centre \citep{Deeg2001,Heller2019} or average it over an annulus \citep{Kipping2011LUNA,SahaSengupta2022}. For the power-2 law \citep{Maxted2018}, the \texttt{qpower2} algorithm \citep{MaxtedGill2019qpower2} incorporates a second-order correction. Analogous low-order expansions are widely used in related astrophysical problems: models of the Rossiter--McLaughlin effect expand the occulted intensity to first order in the same manner \citep{Ohta2005,Hirano2011,Boue2013}, and finite-source gravitational microlensing models expand the magnification in powers of the source radius up to fourth order (the quadrupole and hexadecapole approximations; \citealt{WittMao1994,Gould2008,PejchaHeyrovsky2009,Cassan2017,Bozza2018}). All of these approximations operate at a fixed low order, and their regime of validity is assessed empirically.

This paper presents a fast, high-precision series framework for computing limb-darkened transit light curves for radius ratios up to $p\approx0.3$ (with a mathematically proven error bound up to $p=0.2$). Several of our mathematical derivations were assisted by Anthropic's Claude large-language model \citep{Anthropic2026ClaudeOpus}. To eliminate the possibility of algebraic or analytical slips, every theorem, closed form, derivative, and error bound in this paper and its online supplement (with the sole exception of the differential-Galois non-integrability remark in Sect.~\ref{sec:noclosed}) has been formally verified in the Lean~4 proof assistant against Mathlib with zero unproved gaps and only standard logical axioms. Our starting point is the interior phase of a transit between second and third contact, $0\le z\le 1-p$, during which the occulter forms a complete disk inside the stellar boundary and the flux deficit equals the disk average of a function that is analytic across the occulter. The interior phase accounts for a fraction $(1-p)/(1+p)$ of a central transit, corresponding to more than 96\,\% of the in-transit duration for an Earth-sized body crossing a Sun-like star (Table~\ref{tab:coverage}). Section~\ref{sec:flux} sets out the geometry and notation, expresses the transit flux of a power-law intensity profile in terms of the blocked integral $P_\alpha$ and its one-dimensional line-integral forms, and illustrates which regime of a transit each of our methods covers. Section~\ref{sec:exact} presents exact closed-form representations of $P_\alpha$ in terms of Appell and Gauss hypergeometric functions, alongside exact analytical expressions for the partial derivatives of the flux. Section~\ref{sec:strategy} explains why evaluating these closed forms directly is computationally impractical and outlines our hybrid evaluation strategy, summarised in a decision flow chart. Section~\ref{sec:series} derives the interior series, recasts its partial sums into an explicit polynomial form, establishes a closed-form upper bound on the truncation error, uses this bound to define the separation cut-off $z_c$ below which the series is evaluated, and connects the expansion to the classical mean-value theorem of \citet{Pizzetti1909}. Section~\ref{sec:contact} treats ingress, egress, and the narrow transition band immediately inside second and third contact, first with a fixed-node quadrature rule for the limb integral in Bartky's variable (our default) and then summarises series expansions of the hypergeometric flux about the contact points, which carry a certified piecewise error bound and are detailed in an online supplement. Section~\ref{sec:numerics} introduces our software implementations, verifies our methods numerically, benchmarks them against \texttt{batman}, and evaluates their computational cost and impact on Bayesian parameter inference. Section~\ref{sec:discussion} discusses general limb-darkening profiles, the singular behaviour at second contact, and our open-source software implementations, while Sect.~\ref{sec:conclusions} summarises our conclusions. Table~\ref{tab:notation} in Appendix~\ref{app:notation} lists the principal symbols together with the sections or equations where they are introduced.

\section{Transit flux of a power-law intensity} \label{sec:flux}

\subsection{Geometry and intensity law} \label{sec:geometry}

\begin{figure}
\centering
\begin{tikzpicture}[scale=2.9, >={Stealth[length=1.6mm]}, font=\small]
  \def\p{0.2} \def\b{-0.36} \def\cx{-0.47}
  \foreach \i in {120,119,...,1} {
    \pgfmathsetmacro{\rr}{\i/120}
    \pgfmathsetmacro{\muu}{sqrt(max(1-\rr*\rr,0))}
    \pgfmathsetmacro{\II}{1-0.4*(1-\muu)-0.25*(1-\muu)*(1-\muu)}
    \pgfmathsetmacro{\tt}{(1-\II)/0.65}
    \pgfmathsetmacro{\cR}{1.00-0.30*\tt}\pgfmathsetmacro{\cG}{0.96-0.56*\tt}\pgfmathsetmacro{\cB}{0.78-0.68*\tt}
    \definecolor{ldcol}{rgb}{\cR,\cG,\cB}
    \fill[ldcol] (0,0) circle (\rr);
  }
  \draw[line width=0.9pt] (0,0) circle (1);
  \fill (0,0) circle (0.35pt);
  \node[above right, inner sep=0.5pt] at (0,0) {$O$};
  \draw[dotted] (0,0) circle (0.63);
  \draw[dotted] (0,0) circle (0.8);
  \draw[dotted] (0,0) circle (1.2);
  \node[font=\footnotesize, above, inner sep=0.8pt] at (0,0.63) {$z=z_c$};
  \node[font=\footnotesize, above, inner sep=0.8pt] at (0,0.8) {$z=1-p$};
  \node[font=\footnotesize, fill=white, inner sep=0.8pt] at (0,1.2) {$z=1+p$};
  \draw[dashed, gray] (-1.45,\b) -- (1.5,\b);
  \draw[<->, gray] (-1.3,0) -- (-1.3,\b) node[midway, left, black] {$b$};
  \draw[gray] (-1.3,0) -- (-0.02,0);
  \foreach \x in {\cx, 0.629, 0.937, 1.25} {
    \filldraw[fill=white, line width=0.7pt] (\x,\b) circle (\p);
    \fill (\x,\b) circle (0.3pt);
  }
  \node[font=\footnotesize, inner sep=1pt] at (\cx,{\b-\p-0.1}) {interior};
  \node[font=\footnotesize, inner sep=1pt] at (0.60,{\b+\p+0.1}) {band};
  \node[font=\footnotesize, fill=white, inner sep=1pt] at (1.02,{\b-\p-0.11}) {limb crossing};
  \node[font=\footnotesize, fill=white, inner sep=1pt] at (1.30,{\b+\p+0.1}) {no overlap};
  \coordinate (C) at (\cx,\b);
  \pgfmathsetmacro{\ang}{atan2(\b,\cx)}
  \coordinate (Q) at ($(C)+({\ang-150}:0.19)$);
  \draw[->] (0,0) -- (C) node[pos=0.45, below right=-1.5pt, inner sep=1pt] {$z$};
  \draw[->] (0,0) -- (Q) node[pos=0.6, above=-1pt, inner sep=1pt] {$r$};
  \draw[->] (C) -- (Q) node[pos=0.62, left=-1pt, inner sep=1pt] {$\rho$};
  \draw (C) -- ++(320:\p) node[pos=0.55, below left=-2.5pt, inner sep=1pt] {$p$};
  \draw ($(C)+({\ang}:0.07)$) arc ({\ang}:{\ang-150}:0.07);
  \node[inner sep=0.5pt, font=\footnotesize] at ($(C)+({\ang-32}:0.115)$) {$\phi$};
  \fill (Q) circle (0.3pt);
\end{tikzpicture}
\caption{Geometry and the four regimes of a transit. The stellar disk has unit radius and centre $O$; an occulter of radius $p$ with centre at projected separation $z$ moves along a chord at impact parameter $b$ (dashed). A point on the occulting disk has polar coordinates $(\rho,\phi)$ relative to the occulter centre and radial distance $r$ from $O$, where the stellar surface elevation is $\mu=\sqrt{1-r^2}$. The dotted circles mark the loci of the occulter centre at the series cut-off $z=z_c$, at second and third contact ($z=1-p$), and at first and fourth contact ($z=1+p$). These boundaries divide the transit into the interior ($z\le z_c$, evaluated via the interior series), the transition band just inside the limb ($z_c<z<1-p$), the limb crossing ($1-p<z<1+p$), and the unocculted baseline ($z\ge1+p$). The shading of the stellar disk shows its surface brightness for the quadratic law with $(u_1,u_2)=(0.40,0.25)$, from $I=1$ at the centre to $I=0.35$ at the limb; the occulters are drawn as open circles. Shown for $p=0.2$.}
\label{fig:geometry}
\end{figure}
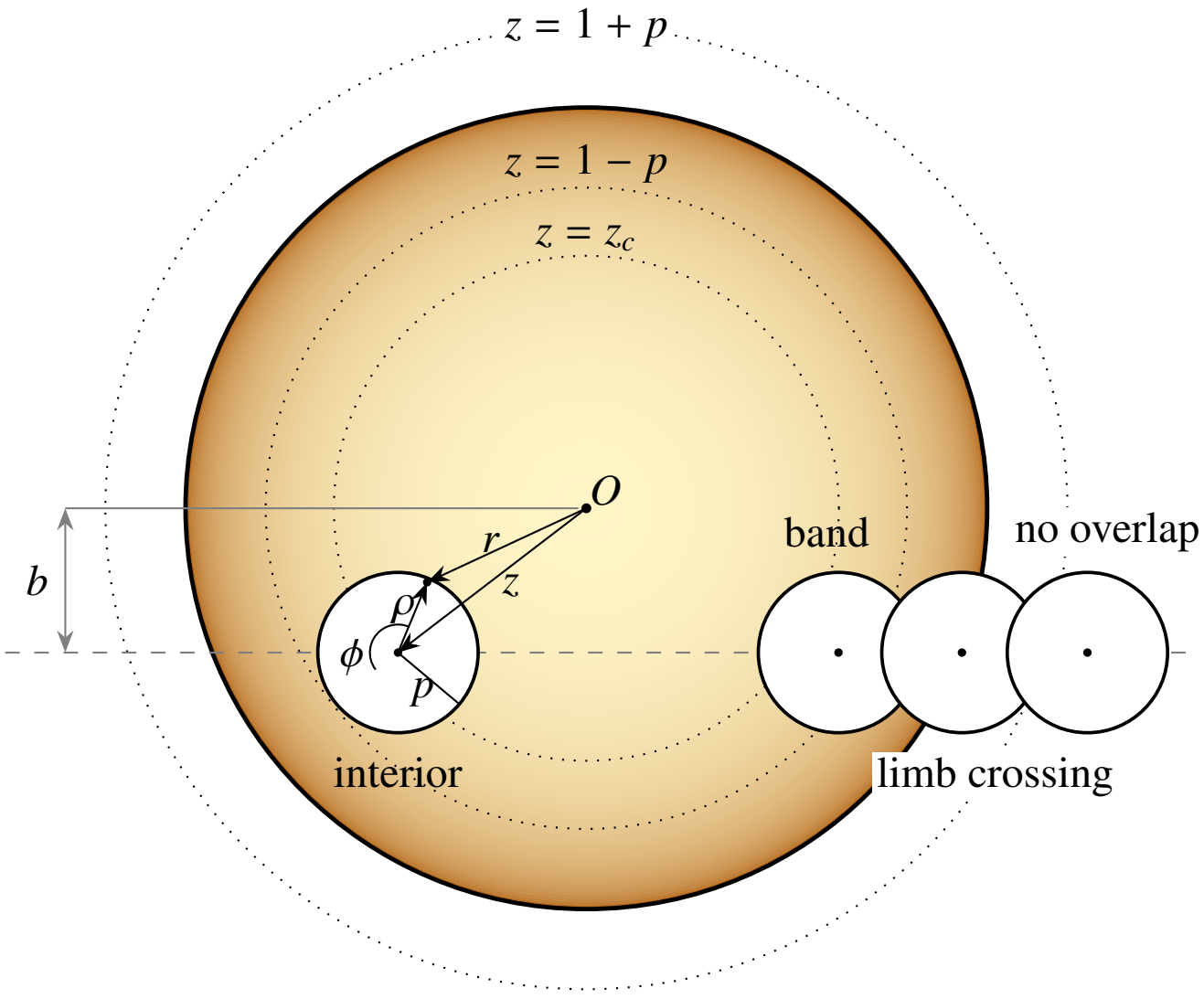

Figure~\ref{fig:geometry} illustrates the transit geometry. We model the projected stellar disk as a unit disk centred at $O$, where $r$ denotes the radial distance from $O$ and $\mu=\sqrt{1-r^2}$ is the elevation of the stellar surface above the sky plane (equivalently, the cosine of the heliocentric angle between the line of sight and the outward surface normal). We consider stellar specific intensity profiles that can be expressed as a linear combination of powers of $\mu$,
\begin{equation}
I(\mu)=\sum_i c_i\,\mu^{\alpha_i},\qquad \alpha_i\ge 0 . \label{eq:law}
\end{equation}
This general parametrization encompasses the uniform, linear, quadratic, square-root, power-2 \citep{Maxted2018}, and four-parameter \citep{Claret2000} limb-darkening laws; Table~\ref{tab:laws} summarises their respective exponents and coefficients. Integrating $I(\mu)$ over the unit disk yields the unocculted stellar flux, $F_\star=\int I\,\dd A = 2\pi\sum_i c_i/(\alpha_i+2)$.

\begin{table*}
\centering
\caption{Standard limb-darkening laws as sums of powers of $\mu$, Eq.~(\ref{eq:law}).  The four-parameter law is also referred to as ``non-linear" by \citet{Claret2000}, and it includes the 3-parameter law favored by \citet{Sing2009} with $d_1=0$.}
\label{tab:laws}
\begin{tabular}{llll}
\hline\hline
Law & $I(\mu)$ & exponents $\alpha_i$ & coefficients $c_i$ \\
\hline
uniform & $1$ & $0$ & $1$ \\
linear & $1-u(1-\mu)$ & $0,\ 1$ & $1-u,\ u$ \\
quadratic & $1-u_1(1-\mu)-u_2(1-\mu)^2$ & $0,\ 1,\ 2$ & $1-u_1-u_2,\ u_1+2u_2,\ -u_2$ \\
square-root & $1-u_1(1-\mu)-u_2(1-\sqrt\mu)$ & $0,\ \tfrac12,\ 1$ & $1-u_1-u_2,\ u_2,\ u_1$ \\
power-2 & $1-c(1-\mu^\alpha)$ & $0,\ \alpha$ & $1-c,\ c$ \\
four-parameter & $1-\sum_{n=1}^4 d_n(1-\mu^{n/2})$ & $0,\ \tfrac12,\ 1,\ \tfrac32,\ 2$ & $1-\sum_n d_n,\ d_1,\ d_2,\ d_3,\ d_4$ \\
\hline
\end{tabular}
\end{table*}

An opaque circular occulter of radius $p$ lies at a projected centre-to-centre separation $z$ from $O$, with both lengths measured in units of the stellar radius. Let
\begin{equation}
P_\alpha(z,p)=\int_{\rm occulted}(1-r^2)^{\alpha/2}\,\dd A \label{eq:Pdef}
\end{equation}
denote the integral of $\mu^\alpha$ over the occulted portion of the stellar disk, so that the normalised transit flux is
\begin{equation}
F = 1-\frac{1}{F_\star}\sum_i c_i\,P_{\alpha_i}(z,p). \label{eq:fluxP}
\end{equation}
Whenever the occulter lies entirely within the stellar disk ($z+p\le1$), the occulted region coincides with the full occulting disk, and $P_\alpha=\pi p^2 D_\alpha$, where
\begin{equation}
D_\alpha(z,p)=\frac{1}{\pi p^2}\int_{\rho\le p}(1-r^2)^{\alpha/2}\,\dd A \label{eq:D}
\end{equation}
is the disk-averaged value of $(1-r^2)^{\alpha/2}$ over the occulter ($\rho\le p$, with $\rho$ measuring the radial distance from the occulter centre). Equation~(\ref{eq:fluxP}) then takes the form
\begin{equation}
F = 1-\frac{p^2}{2}\,\frac{\sum_i c_i\,D_{\alpha_i}(z,p)}{\sum_i c_i/(\alpha_i+2)} . \label{eq:flux}
\end{equation}
Throughout this paper, we use angle brackets $\avg{f}=(\pi p^2)^{-1}\int_{\rho\le p}f\,\dd A$ to denote the area mean of a function $f$ over the occulting disk; in this notation, $D_\alpha=\avg{(1-r^2)^{\alpha/2}}=\avg{\mu^{\alpha}}$ and, in particular, $D_1=\avg{\mu}$. 

We formulate our expressions in terms of the normalised mean $D_\alpha$ inside the disk, where it forms the natural basis for a series expansion, and in terms of the unnormalised integral $P_\alpha$ on the limb, where it enters the flux linearly and keeps both the flux expressions and their $p$-derivatives free of extraneous factors of $p^{-2}$.

As a transit progresses, the occulter centre passes through up to four distinct geometric regimes (Fig.~\ref{fig:geometry}). For $z\ge1+p$, the disks do not overlap and $F=1$. During ingress and egress ($1-p<z<1+p$), the occulter straddles the stellar limb. For $z\le1-p$, the occulter lies completely within the stellar disk and Eq.~(\ref{eq:flux}) applies; within this interior phase, we distinguish the inner domain $z\le z_c$, where the interior series of Sect.~\ref{sec:series} achieves a prescribed tolerance $\tau$ (Corollary~\ref{cor:cut}), from a narrow transition band $z_c<z<1-p$ immediately inside second and third contact, as the flux ceases to be analytic at $z=1-p$ (Sect.~\ref{sec:contact}). An interior phase occurs if and only if $p<1$ and the transit impact parameter satisfies $b<1-p$. Grazing transits ($b \ge 1-p$) lack an interior phase altogether, whereas radius ratios $p>1$ arise in exoplanetary systems essentially only when planets transit white dwarfs.

\subsection{Integer values of $\alpha$}

Whenever $\alpha$ is a non-negative even integer, the integrand in Eq.~(\ref{eq:D}) is a polynomial in the sky-plane Cartesian coordinates, and $D_\alpha$ reduces to a simple elementary expression, such as $D_0=1$ and $D_2 = 1-z^2-p^2/2$. During limb crossing, $P_0$ is the area of the asymmetric lens formed by two intersecting circles, while $P_2$ is an algebraic function of $z$ and $p$. 

For the standard quadratic limb-darkening law, $I(\mu)=1-u_1(1-\mu)-u_2(1-\mu)^2$, Eq.~(\ref{eq:flux}) simplifies to
\begin{equation}
F = 1-p^2\,\Omega\left[\,1-u_1-2u_2+(u_1+2u_2)\,D_1+u_2\left(z^2+\tfrac{p^2}{2}\right)\right], \label{eq:quad}
\end{equation}
with normalisation factor $\Omega = (1-u_1/3-u_2/6)^{-1}$. Here, the sole non-elementary quantity is the disk average $D_1=\avg{\mu}$. In the notation of \citet{MandelAgol2002}, this quantity is related to $\lambda_d$ via $p^2 D_1 = \lambda_d+\tfrac{2}{3}\Theta(p-z)$, while in the notation of \citet{Agol2020} it satisfies $p^2D_1 = \tfrac{2}{3}-s_1/\pi$.

\subsection{Line-integral forms} \label{sec:lineint}

Whenever $z>p$, the stellar centre $O$ lies outside the occulting disk. Applying Green's theorem with the radial vector field $\mathbf r\,G(r)/r^2$, where $G(r)=\int_0^r(1-r'^2)^{\alpha/2}r'\,\dd r'=[1-(1-r^2)^{\alpha/2+1}]/(\alpha+2)$, reduces the two-dimensional area integral in Eq.~(\ref{eq:Pdef}) to a one-dimensional line integral along the arc of the occulter's rim contained within the stellar disk. In the polar coordinates $(\rho,\phi)$ of Fig.~\ref{fig:geometry}, a point on the occulter's rim satisfies $r^2=z^2+p^2+2zp\cos\phi$. For an occulter lying entirely inside the stellar disk, the normalised mean is thus given by
\begin{equation}
D_\alpha=\frac{1}{\pi p}\int_0^{2\pi}\frac{1-(1-r^2)^{\alpha/2+1}}{(\alpha+2)\,r^2}\,(p+z\cos\phi)\,\dd\phi . \label{eq:ref}
\end{equation}
Changing the integration variable to $s=r^2$, with $s_-=(z-p)^2$ and $s_+=(z+p)^2$, transforms this line integral into the algebraic one-dimensional form
\begin{equation}
P_\alpha=-\frac{1}{\alpha+2}\int_{s_-}^{s_{\max}}(1-s)^{\alpha/2+1}\left[1+\frac{p^2-z^2}{s}\right]\frac{\dd s}{\sqrt{(s-s_-)(s_+-s)}}, \label{eq:P1d}
\end{equation}
where the upper limit of integration is $s_{\max}=1$ when the occulter straddles the stellar limb ($1-p<z<1+p$) and $s_{\max}=s_+$ when it lies entirely within the stellar disk. Equation~(\ref{eq:ref}) serves both as our numerical reference---evaluated via adaptive arbitrary-precision quadrature (Sect.~\ref{sec:numerics})---and as the fallback path in our implementation via Gauss--Jacobi quadrature (Sect.~\ref{sec:strategy}). Equation~(\ref{eq:P1d}), in turn, provides the analytical starting point for the exact closed forms and series expansions derived below.

We express these analytical representations in terms of the set of auxiliary variables
\begin{equation}
x=1-(z-p)^2,\quad k=\frac{x}{4zp},\quad \kappa=\frac1k,\quad y=1-k,\quad y'=1-\kappa , \label{eq:vars}
\end{equation}
where $x=1-s_-$ measures the radial incursion of the occulter's inner edge into the stellar disk. During limb crossing, the elliptic parameter $k$ increases monotonically from $k=0$ at first contact ($z=1+p$) to $k=1$ at second contact ($z=1-p$). Inside the stellar disk, $k>1$, and its reciprocal $\kappa$ decreases from $\kappa=1$ at second contact to $\kappa=0$ at $z=p$. The complementary variables $y$ and $y'$ measure the distance from second contact on the exterior and interior sides, respectively, while $x=4zpk$ attains its limb-crossing maximum of $x=4p(1-p)$ at second contact. The principal notation is summarised in Table~\ref{tab:notation}.

\subsection{Anatomy of a light curve} \label{sec:anatomy}

\begin{figure*}
\centering
\includegraphics[width=\textwidth]{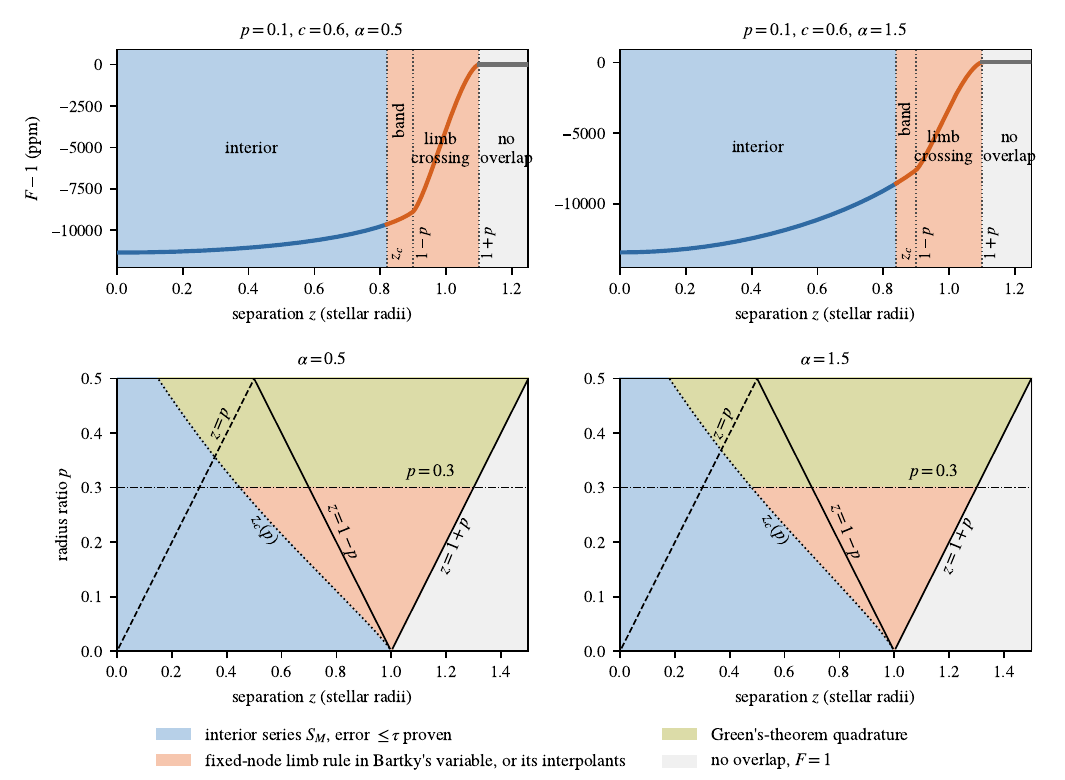}
\caption{Method assignment across a transit light curve for the power-2 law $I(\mu)=1-c(1-\mu^\alpha)$ with $c=0.6$ and default tolerance $\tau=10^{-9}$. \emph{Top:} transit light curve for $p=0.1$ as a function of projected separation $z$, shown for $\alpha=\tfrac12$ (left) and $\alpha=\tfrac32$ (right) across the four geometric regimes of Fig.~\ref{fig:geometry}. The interior series $S_M$ (Sect.~\ref{sec:series}) evaluates the flux up to $z_c$ (blue), while the fixed-node limb rule (Sect.~\ref{sec:trap}) spans both the transition band and the limb crossing (salmon). \emph{Bottom:} corresponding domain decomposition in the $(z,p)$ plane (cf.\ Fig.~3 of \citealt{Agol2020}): the interior series covers $z\le z_c(p)$ (blue region bounded by dotted curve), the fixed-node limb rule or its Chebyshev interpolants cover $z_c<z<1+p$ for $p<0.3$ (salmon region), and Green's-theorem quadrature handles larger occulters (green; Sect.~\ref{sec:strategy}). Comparing the left and right panels shows that the exponent $\alpha$ shifts the cut-off $z_c$ (at $p=0.1$, from $0.820$ for $\alpha=\tfrac12$ to $0.839$ for $\alpha=\tfrac32$) but otherwise leaves the assignment of methods unchanged. For the uniform, linear, and quadratic laws, the closed-form elliptic-integral solution of \citet{MandelAgol2002} replaces both the limb rule and numerical quadrature. The contact expansions and their certified piecewise forms (Sect.~\ref{sec:contactexp}) span the same limb region for $p\le0.2$ when a rigorous error bound is requested.}
\label{fig:anatomy}
\end{figure*}

Figure~\ref{fig:anatomy} previews our computational partition of a transit light curve, illustrated for the power-2 law at two representative exponents: it shows which analytical or numerical representation evaluates the flux at each projected separation $z$, and how these domains map onto the $(z,p)$ plane. Four distinct evaluation regions emerge. First, for $z\le z_c$, the flux is computed from the elementary interior series of Sect.~\ref{sec:series} with a mathematically proven truncation error below $\tau$; the boundary $z_c$ depends on $p$, the limb-darkening law, and $\tau$, encompassing nearly the entire interior phase for small planets. Second, for $z_c<z<1+p$ and $p<0.3$, the limb integral is evaluated either via the fixed-node trapezoid rule of Sect.~\ref{sec:trap} or via Chebyshev interpolants constructed from it. Third, for larger occulters ($p\ge 0.3$), where neither the fixed-node rule nor the contact expansions of Sect.~\ref{sec:contactexp} meet the target tolerance, the algorithm falls back to Green's-theorem quadrature of Eq.~(\ref{eq:ref}). Fourth, for $z\ge 1+p$, the star is unocculted ($F=1$). Varying the exponent $\alpha$ shifts the cut-off boundary $z_c(p)$ without altering the overall partitioning strategy. The analytical reasons that necessitate this domain decomposition---and render a direct evaluation of the exact closed forms of Sect.~\ref{sec:exact} impractical---are examined in Sect.~\ref{sec:strategy}.

Readers interested mainly in applying the method may skip from here to Sect.~\ref{sec:numerics}, which introduces our software and tests it, and to the discussion and conclusions in Sects.~\ref{sec:discussion} and \ref{sec:conclusions}. Sections~\ref{sec:exact}--\ref{sec:contact} derive the algorithm in detail for readers who wish to follow or verify it.

\section{Exact expressions} \label{sec:exact}

In this section we summarize the closed-form expressions for the occulted flux, and we give novel expressions for its derivatives.

\subsection{Hypergeometric closed forms} \label{sec:hyp}

When $s_{\max}=1$, Eq.~(\ref{eq:P1d}) corresponds to Case~II of the nonlinear limb-darkening solution of \citet{MandelAgol2002}. Rescaling the integration variable via $s=1-xt$ on the limb and $s=s_-+4zp\,t$ inside the disk, with $0\le t\le1$, maps the integration domain onto the unit interval. Under Euler's integral representations for the Gauss hypergeometric function ${}_2F_1$ and Appell's two-variable hypergeometric function $F_1$ \citep[16.15.1]{DLMF}, the constant term in the bracket of Eq.~(\ref{eq:P1d}) integrates to ${}_2F_1$, while the $(p^2-z^2)/s$ term integrates to $F_1$. Across the stellar limb ($1-p<z<1+p$), this yields
\begin{equation}
\begin{aligned}
P_\alpha={}&-\frac{x^{\alpha/2+1}\sqrt{k}}{\alpha+2}\,B\!\left(\tfrac12,\tfrac{\alpha}{2}+2\right)\Biggl[{}_2F_1\!\left(\tfrac12,\tfrac12;\tfrac{\alpha+5}{2};k\right)\\
&-\frac{z+p}{z-p}\,F_1\!\left(\tfrac12;\tfrac12,1;\tfrac{\alpha+5}{2};\,k,\,-\frac{x}{(z-p)^2}\right)\Biggr],
\end{aligned} \label{eq:F1limb}
\end{equation}
where $B(\cdot,\cdot)$ denotes Euler's Beta function. Inside the stellar disk ($p<z\le1-p$), the corresponding expression is
\begin{equation}
\begin{aligned}
P_\alpha={}&-\frac{\pi\,x^{\alpha/2+1}}{\alpha+2}\Bigl[{}_2F_1\!\left(-\tfrac{\alpha}{2}-1,\tfrac12;1;\kappa\right)\\
&-\frac{z+p}{z-p}\,F_1\!\left(\tfrac12;-\tfrac{\alpha}{2}-1,1;1;\,\kappa,\,-\frac{4zp}{(z-p)^2}\right)\Bigr].
\end{aligned} \label{eq:F1in}
\end{equation}
Up to notation, Eq.~(\ref{eq:F1limb}) recovers the four-parameter limb-darkening expression of \citet{MandelAgol2002}, whose Appell function takes the arguments $(a-1)/a$ and $(1-a)/(b-a)$ with $a=s_-$ and $b=s_+$; its generalisation to arbitrary real exponents was recently given by \citet{2026MNRAS.549ag830C}. We verified both Eqs.~(\ref{eq:F1limb}) and (\ref{eq:F1in}) to 30 significant digits against numerical quadrature of Eq.~(\ref{eq:P1d}). However, the defining double power series of $F_1$ converges only inside the unit polydisc, where both arguments have modulus strictly below unity. In Eq.~(\ref{eq:F1in}), the second argument exceeds unity in modulus whenever $z<(3+2\sqrt2)\,p\approx5.8p$---spanning most of the interior phase for all but the smallest occulters---while in Eq.~(\ref{eq:F1limb}) it exceeds unity for $z-p<1/\sqrt2$, which occurs on the limb once $p>(1-1/\sqrt2)/2\approx0.15$. Furthermore, at second contact ($z=1-p$), the first argument of both expressions reaches the unit circle ($k=\kappa=1$), where the Gauss and Appell power series converge only algebraically. Practical evaluation of these exact closed forms therefore requires analytic continuation (Sect.~\ref{sec:strategy}).

To bypass the unit-polydisc restriction of the second argument, we can expand the factor $1/s$ in a single-index geometric series. Writing $s=1-x(1-\xi)$ with $\xi=(1-s)/x\in[0,1]$, the identity $1/s=\sum_{j\ge0}x^j(1-\xi)^j$ converges uniformly for all $z>p$. Integrating term by term---which corresponds to a standard transformation and single-series reduction of $F_1$ \citep[Ch.~16]{DLMF}---replaces the bivariate Appell function on the limb with a single-index series of univariate Gauss hypergeometric functions in $k$:
\begin{equation}
\begin{aligned}
P_\alpha={}&-\frac{x^{\alpha/2+1}\sqrt{k}}{\alpha+2}\sum_{j\ge0}\zeta_j\,B\!\left(\tfrac12,\tfrac{\alpha}{2}+2+j\right)\\
&\times{}_2F_1\!\left(\tfrac12,\tfrac12;\tfrac{\alpha+5}{2}+j;k\right), \label{eq:ingress}
\end{aligned}
\end{equation}
where $\zeta_0=1+p^2-z^2$ and $\zeta_j=(p^2-z^2)\,x^j$ for $j\ge1$. In the interior regime ($s_{\max}=s_+$), the same geometric expansion yields, in terms of $\kappa=1/k$,
\begin{equation}
P_\alpha=-\frac{\pi\,x^{\alpha/2+1}}{\alpha+2}\sum_{j\ge0}\zeta_j\,{}_2F_1\!\left(-\tfrac{\alpha}{2}-1-j,\tfrac12;1;\kappa\right). \label{eq:interiorhyp}
\end{equation}
Equation~(\ref{eq:ingress}) coincides with the single-index expansion in Gauss hypergeometric functions employed by \citet{Colavecchia2001} to evaluate $F_1$ within its domain of convergence. The terms of both series decrease geometrically as $x^j$; across the limb crossing, $x$ attains its maximum at second contact, where $x=4p(1-p)$---taking the value $0.036$ for an Earth--Sun analogue ($p=0.009$) and $0.36$ for a Jupiter-sized planet ($p=0.1$).

\subsection{Derivatives} \label{sec:derivs}

Gradient-based light-curve fitting and Hamiltonian Monte Carlo inference benefit substantially from exact analytical partial derivatives of the transit flux with respect to $z$, $p$, and the limb-darkening coefficients \citep[e.g.,][]{Agol2020}. Notably, unlike $P_\alpha$ itself, its first partial derivatives admit closed forms involving univariate Gauss hypergeometric functions alone. While \citet{Agol2020} derived the corresponding expressions in terms of complete elliptic integrals for polynomial limb-darkening laws, to our knowledge the general closed-form derivatives for arbitrary real exponents $\alpha$ have not been presented previously. Because an infinitesimal translation or rescaling of the occulter alters the blocked integral $P_\alpha$ exclusively along the arc of the occulter's rim that lies inside the stellar disk, Leibniz's integral rule yields $\partial P_\alpha/\partial p=p\oint(1-r^2)^{\alpha/2}\,\dd\phi$ and $\partial P_\alpha/\partial z=p\oint(1-r^2)^{\alpha/2}\cos\phi\,\dd\phi$, integrated along that interior arc. Substituting $1-r^2=x\,(1-\kappa\cos^2\tfrac\phi2)$ and applying Euler's integral representation for ${}_2F_1$, we obtain inside the stellar disk ($z+p<1$)
\begin{equation}
\begin{aligned}
\frac{\partial P_\alpha}{\partial p}&=2\pi p\,x^{\alpha/2}\,{}_2F_1\!\left(-\tfrac{\alpha}{2},\tfrac12;1;\kappa\right),\\
\frac{\partial P_\alpha}{\partial z}&=2\pi p\,x^{\alpha/2}\left[{}_2F_1\!\left(-\tfrac{\alpha}{2},\tfrac32;2;\kappa\right)-{}_2F_1\!\left(-\tfrac{\alpha}{2},\tfrac12;1;\kappa\right)\right],
\end{aligned} \label{eq:dPin}
\end{equation}
and, since $P_\alpha=\pi p^2D_\alpha$ in this regime, $\partial D_\alpha/\partial z=(\pi p^2)^{-1}\,\partial P_\alpha/\partial z$ and $\partial D_\alpha/\partial p=(\pi p^2)^{-1}\,\partial P_\alpha/\partial p-2D_\alpha/p$. Across the stellar limb ($1-p<z<1+p$), the corresponding partial derivatives take the form
\begin{equation}
\begin{aligned}
\frac{\partial P_\alpha}{\partial p}={}&2p\,x^{\alpha/2}\sqrt k\;B\!\left(\tfrac12,\tfrac{\alpha}{2}+1\right){}_2F_1\!\left(\tfrac12,\tfrac12;\tfrac{\alpha+3}{2};k\right),\\
\frac{\partial P_\alpha}{\partial z}={}&2p\,x^{\alpha/2}\sqrt kB\!\left(\tfrac12,\tfrac{\alpha}{2}+1\right)\Bigl[2k\,(\alpha+3)^{-1}{}_2F_1\!\left(\tfrac12,\tfrac32;\tfrac{\alpha+5}{2};k\right)\\
&-{}_2F_1\!\left(\tfrac12,\tfrac12;\tfrac{\alpha+3}{2};k\right)\Bigr].
\end{aligned} \label{eq:dPlimb}
\end{equation}
These exact first derivatives require evaluating only one or two Gauss hypergeometric functions and avoid both Appell's $F_1$ and any infinite sum over $j$. Numerically, we evaluate each Gauss function from its Maclaurin series for arguments up to $\tfrac12$ and, for larger arguments, from the hypergeometric connection formula at unit argument (Eq.~\ref{eq:conn} in Sect.~\ref{sec:secondcontact}; or its logarithmic counterpart) expanded in $y=1-k$ or $y'=1-\kappa$, with all series coefficients precomputed once per exponent. We verified that all four derivative formulae in Eqs.~(\ref{eq:dPin}) and (\ref{eq:dPlimb}) agree with arbitrary-precision numerical differentiation of the defining integral to $10^{-18}$ relative accuracy. Given the unocculted flux $F_\star=2\pi\sum_ic_i/(\alpha_i+2)$ and the normalised flux of Eq.~(\ref{eq:fluxP}), the partial derivatives of $F$ follow immediately as
\begin{equation}
\frac{\partial F}{\partial z}=-\frac{1}{F_\star}\sum_i c_i\,\frac{\partial P_{\alpha_i}}{\partial z},\qquad
\frac{\partial F}{\partial p}=-\frac{1}{F_\star}\sum_i c_i\,\frac{\partial P_{\alpha_i}}{\partial p}, \label{eq:dFdzp}
\end{equation}
\begin{equation}
\frac{\partial F}{\partial c_i}=-\frac{1}{F_\star}\left[P_{\alpha_i}-(1-F)\,\frac{2\pi}{\alpha_i+2}\right], \label{eq:dFdc}
\end{equation}
and, for a law with a free exponent (such as $\alpha$ in the power-2 law),
\begin{equation}
\begin{aligned}
\frac{\partial F}{\partial \alpha_i}&=-\frac{c_i}{F_\star}\left[\frac{\partial P_{\alpha_i}}{\partial \alpha_i}+(1-F)\,\frac{2\pi}{(\alpha_i+2)^2}\right],\\
\frac{\partial P_\alpha}{\partial \alpha}&=\int_{\rm occulted}\mu^\alpha\ln\mu\;\dd A .
\end{aligned} \label{eq:dFdalpha}
\end{equation}
Unlike $z$ and $p$, the exponent $\alpha$ enters the parameters rather than the argument of the Gauss functions in Eqs.~(\ref{eq:F1limb})--(\ref{eq:interiorhyp}), so $\partial P_\alpha/\partial\alpha$ has no comparable closed form in terms of ${}_2F_1$. In our Julia implementation (Sect.~\ref{sec:software}), it is obtained in the interior by differentiating the interior series of Sect.~\ref{sec:series} with respect to $\alpha$ (the derivatives of its coefficients are precomputed once per exponent) and, across the limb, from Richardson-extrapolated central differences in $\alpha$ of the limb solution.

\subsection{No elementary closed form} \label{sec:noclosed}

When $\alpha$ is a non-negative even integer, $P_\alpha$ reduces to an elementary function (Sect.~\ref{sec:geometry}). For all other exponents, $D_\alpha$ admits no closed-form expression in terms of Liouvillian functions---those constructed from rational functions via algebraic operations, exponentials, and indefinite integration---and a fortiori no closed form in elementary functions. Specifically, the two contiguous Gauss hypergeometric functions appearing in $\partial P_\alpha/\partial z$ of Eq.~(\ref{eq:dPin}) satisfy a second-order hypergeometric differential equation with exponent differences $(0,\tfrac{\alpha+1}{2},\tfrac{\alpha+1}{2})$. By Kimura's theorem \citep{Kimura1969}, the differential Galois group of this equation possesses a solvable identity component if and only if $\alpha$ is an even integer. Consequently, for any non-even $\alpha$, neither $\partial D_\alpha/\partial z$ nor its antiderivative $D_\alpha$ is Liouvillian. An identical obstruction holds during ingress and egress, where the derivatives of Eq.~(\ref{eq:dPlimb}) involve ${}_2F_1(\tfrac12,\tfrac12;\tfrac{\alpha+3}{2};k)$ and ${}_2F_1(\tfrac12,\tfrac32;\tfrac{\alpha+5}{2};k)$. For exponents $\alpha$ that are not even integers, exact closed-form representations of $P_\alpha$ therefore exist only in terms of higher transcendental functions, such as the Gauss and Appell hypergeometric representations of Eqs.~(\ref{eq:F1limb})--(\ref{eq:interiorhyp}). For the quadratic family ($\alpha\in\{0,1,2\}$), these representations reduce to the complete elliptic integrals of \citet{MandelAgol2002}.

\section{Evaluation strategy} \label{sec:strategy}

While the hypergeometric closed forms of Sect.~\ref{sec:exact} are mathematically exact, evaluating them directly does not offer a practical route to computing transit light curves. Unlike complete elliptic integrals, which benefit from rapid iterative algorithms \citep{Bulirsch1969}, no standard fast routine exists for Appell's two-variable function $F_1$: its defining double power series converges only inside the unit polydisc, excluding most of the transit (Sect.~\ref{sec:hyp}), and the general-purpose algorithm of \citet{ColavecchiaGasaneo2004} must combine that power series with analytic continuation and numerical integration of the governing partial differential equations. Even the single-index expansion of Eqs.~(\ref{eq:ingress})--(\ref{eq:interiorhyp}), which converges for all $z>p$, proves computationally expensive when summed anew at every sample. Evaluating each Gauss hypergeometric function via its Maclaurin series for $k\le\tfrac12$ and via the connection formula of Eq.~(\ref{eq:conn}) for $k>\tfrac12$ (with all series coefficients precomputed for a given exponent), we measured execution times of 3.7--21\,$\mu$s per sample at $\alpha=0.5$ and $0.6$ for $p\in\{0.02, 0.1, 0.2\}$ (matching a 30-digit reference to within $3\times10^{-16}$), because dozens of hypergeometric series must be summed at every time step. This direct summation is two to ten times slower than an optimised Green's-theorem quadrature of Eq.~(\ref{eq:ref}). Consequently, existing transit codes resort to numerical quadrature for non-quadratic limb-darkening laws \citep{Kreidberg2015batman,Short2018,jaxoplanet2024}, while fast analytical implementations in complete elliptic integrals remain restricted to the quadratic family \citep{MandelAgol2002,Pal2008,Eastman2013} and, more generally, to polynomial laws \citep{Agol2020}.

\begin{figure*}[t]
\centering
\begin{tikzpicture}[
  node distance=4mm and 9mm,
  >={Stealth[length=2.2mm]},
  every node/.style={font=\normalsize},
  term/.style={draw, rounded corners=7pt, align=center, inner sep=4pt, minimum height=8mm},
  proc/.style={draw, rectangle, align=left, inner sep=4pt, minimum height=8mm, text width=0.56\textwidth},
  dec/.style={draw, diamond, aspect=2.4, align=center, inner sep=0pt, minimum width=50mm, minimum height=17mm},
  end/.style={draw, rounded corners=7pt, align=left, inner sep=4pt, minimum height=8mm, text width=0.56\textwidth},
  lab/.style={font=\small, inner sep=2pt},
  line/.style={draw, ->}
]
\node[term, text width=0.30\textwidth] (start) {Separation $z$, radius ratio $p$,\\ law $I(\mu)=\sum_i c_i\,\mu^{\alpha_i}$ (Eq.~\ref{eq:law})};
\node[proc, right=of start] (cut) {Once per light curve: cut-off $z_c$ at which the bound of Eq.~(\ref{eq:fluxbound_gen}) equals $\tau$ (Theorem~\ref{thm:bound}, Sect.~\ref{sec:bounds})};
\node[dec, below=of start] (d1) {$z\ge1+p$?};
\node[end] at (d1 -| cut.west) [anchor=west] (o1) {No overlap: $F=1$};
\node[dec, below=of d1] (d2) {$z\le z_c$?};
\node[end] at (d2 -| cut.west) [anchor=west] (o2) {Interior series $S_M$, $M=11$ (Eqs.~\ref{eq:SM}--\ref{eq:poly}; Eq.~\ref{eq:final} for the quadratic law); error $\le\tau$ proven (Theorems~\ref{thm:series} and \ref{thm:bound})};
\node[dec, below=of d2] (d3) {All $\alpha_i\in\{0,1,2\}$?};
\node[end] at (d3 -| cut.west) [anchor=west] (o3) {Closed form of \citet{MandelAgol2002} in complete elliptic integrals, evaluated as in \citet{Agol2020} (Sect.~\ref{sec:strategy})};
\node[proc, text width=0.34\textwidth, align=center, below=of d3] (p4) {Exponents $\alpha_i=0$ and $2$ in closed form;\\ for each other exponent:};
\node[dec, below=of p4] (d4) {Proven bound\\ required?};
\node[end] at (d4 -| cut.west) [anchor=west] (o4) {Contact expansions in certified pieces (Sect.~\ref{sec:contactexp}); pieces that cannot be certified: Green's-theorem quadrature};
\node[dec, below=of d4] (d5) {$p<0.3$ and\\ $z>p$?};
\node[end] at (d5 -| cut.west) [anchor=west] (o5) {Green's-theorem quadrature of Eq.~(\ref{eq:ref}) with a Gauss--Jacobi rule at the limb crossing (Sect.~\ref{sec:strategy})};
\node[dec, below=of d5] (d6) {$\gtrsim150$ limb samples\\ per light curve?};
\node[end] at (d6 -| cut.west) [anchor=west] (o6) {Chebyshev interpolants of $\mathcal K_{\rm reg}$, $\mathcal K_{\rm sing}$ (Eqs.~\ref{eq:Kdec}--\ref{eq:conn_int}) and of $P_\alpha/k^\nu$ near first contact (Sect.~\ref{sec:trap})};
\node[end, below=of o6] (o7) {Fixed-node trapezoid rule for $\mathcal K$ in Bartky's variable, Eq.~(\ref{eq:J}); for $z<1-p$ along a shifted contour (Sect.~\ref{sec:trap})};

\path[line] (start) -- (d1);
\path[line, dashed] (start) -- (cut);
\path[line] (d1) -- node[lab, above] {yes} (o1);
\path[line] (d1) -- node[lab, right, xshift=1pt] {no} (d2);
\path[line] (d2) -- node[lab, above] {yes} (o2);
\path[line] (d2) -- node[lab, right, xshift=1pt] {no} (d3);
\path[line] (d3) -- node[lab, above] {yes} (o3);
\path[line] (d3) -- node[lab, right, xshift=1pt] {no} (p4);
\path[line] (p4) -- (d4);
\path[line] (d4) -- node[lab, above] {yes} (o4);
\path[line] (d4) -- node[lab, right, xshift=1pt] {no} (d5);
\path[line] (d5) -- node[lab, above] {no} (o5);
\path[line] (d5) -- node[lab, right, xshift=1pt] {yes} (d6);
\path[line] (d6) -- node[lab, above] {yes} (o6);
\path[line] (d6) |- node[lab, pos=0.25, right] {no} (o7);
\end{tikzpicture}
\caption{Decision flow chart for evaluating the transit flux at a projected separation $z$. Samples within $z\le z_c$ use the elementary interior series with a mathematically proven error bound; samples near and across the stellar limb ($z_c<z<1+p$) use the closed-form elliptic-integral solution for the quadratic family and, for other exponents, the fixed-node limb integral of Sect.~\ref{sec:trap}. The contact expansions of Sect.~\ref{sec:contactexp}, which span the same limb region for $p\le0.2$, are employed in their certified piecewise form whenever a proven error bound is required, or may be selected explicitly. The limb-sample threshold reflects the one-time set-up cost of the Chebyshev interpolants; exponents within $\pm0.013$ of an odd integer, as well as interior samples beyond the range of the interior interpolant, are evaluated directly via the trapezoid rule. The condition $z>p$ holds automatically on the limb, where $z>1-p>p$; it can fail only in the transition band when $z_c<p$, which for $p<0.3$ requires tolerances $\tau\lesssim10^{-12}$ (e.g., $z_c\approx0.27$ for $p=0.29$ and $\tau=10^{-12}$). Throughout, $\tau$ denotes the target flux tolerance ($10^{-9}$ by default).}
\label{fig:flow}
\end{figure*}
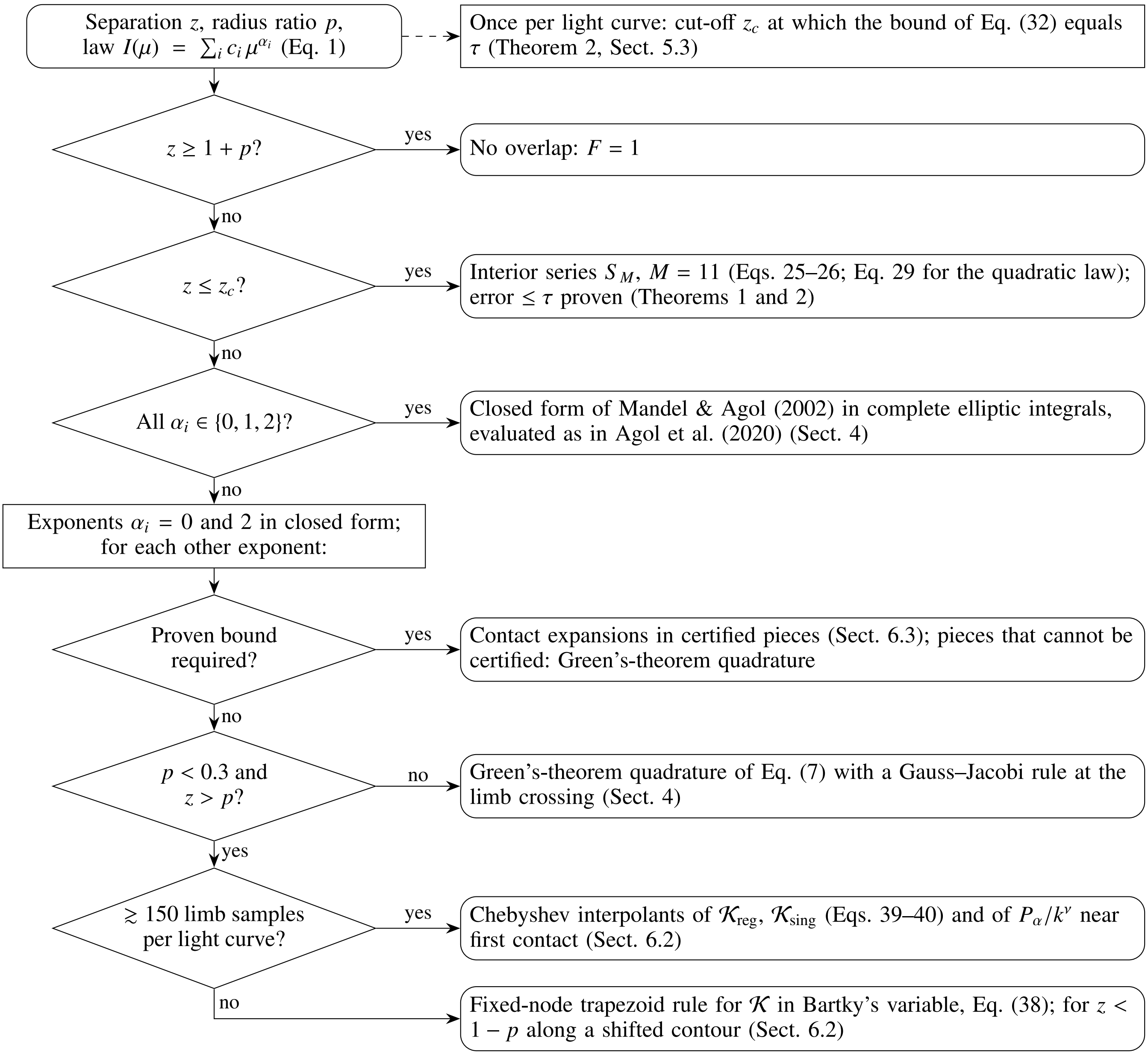

To overcome this bottleneck, we partition the transit into distinct geometric regimes and evaluate $P_\alpha$ in each using a specialized method chosen for both its computational speed and its proven or verified accuracy. Figure~\ref{fig:flow} illustrates the decision logic for an individual sample, while Fig.~\ref{fig:anatomy} maps the resulting method assignment across the $(z,p)$ plane. Our hybrid evaluation strategy comprises five core components:

\begin{itemize}
\item \emph{Interior series} (Sect.~\ref{sec:series}). For $z\le z_c$, the disk mean, $D_\alpha$, is computed from the binomial expansion of Theorem~\ref{thm:series}, truncated at order $M=11$ and evaluated as a polynomial in $1/(1-z^2)$ whose coefficients depend solely on $p$. The separation cut-off $z_c$ is determined once per light curve from the closed-form remainder bound of Theorem~\ref{thm:bound} so that the truncation error never exceeds $\tau$; for small planets, this regime covers nearly the entire interior phase (Table~\ref{tab:coverage}).
\item \emph{Closed form for the quadratic family.} When all exponents satisfy $\alpha_i\in\{0,1,2\}$ (the uniform, linear, and quadratic laws), limb samples are evaluated via the complete elliptic integral solution of \citet{MandelAgol2002}, using a vectorised five-iteration Bulirsch algorithm with the numerically stable elliptic arguments of \citet{Agol2020} (Sect.~\ref{sec:cost}). Because the terms for $\alpha_i=0$ and $2$ are elementary, they are evaluated in closed form for every limb-darkening law.
\item \emph{Fixed-node rule for the limb integral} (Sect.~\ref{sec:trap}). For all other exponents, provided $p<0.3$ and $z>p$ (see the caption of Fig.~\ref{fig:flow} for when the latter matters), the limb integral is recast, via a substitution $\tan\vartheta=\sinh\beta$ of the angle $\vartheta$ along the occulter's rim that is related to Bartky's transformation \citep{Bartky1938}, into a complete integral over the half-line $\beta\ge0$ (Eq.~\ref{eq:J}), for which a fixed-node trapezoid rule converges uniformly to $10^{-15}$ accuracy all the way to both contacts. Light curves containing many limb samples employ Chebyshev interpolants constructed from this rule and the connection formula at second contact (incurring a set-up cost of tens of microseconds and 30--100\,ns per sample), whereas sparser light curves evaluate the trapezoid rule directly (requiring no set-up and 170--300\,ns per sample). This serves as the default limb-evaluation path in our implementation.
\item \emph{Contact expansions} (Sect.~\ref{sec:contactexp}). For $p\le0.2$, the hypergeometric flux representation can alternatively be expanded about first and second contact into elementary series whose coefficients---like those of the interior series---depend solely on $p$ and are precomputed once per light curve. In their certified piecewise form, these expansions carry a rigorous remainder bound, ensuring that, in combination with the interior series, the entire light curve is mathematically guaranteed to within $\tau$. This certified mode is available on request.
\item \emph{Green's-theorem quadrature.} Wherever none of the preceding methods applies---specifically for $p\ge0.3$, where a complex pole of the Bartky integrand approaches the real axis and the $j$-series of the contact expansions converges too slowly, as well as for the rare samples with $z\le p$ outside the interior-series domain---the line integral of Eq.~(\ref{eq:ref}) is evaluated by composite Gauss quadrature. Near the angle $\phi_0$ at which the occulter's rim intersects the stellar limb, the integrand exhibits an endpoint singularity proportional to $(\phi-\phi_0)^{\alpha/2+1}$, which a Gauss--Jacobi rule with matching weight absorbs exactly; this quadrature achieves $10^{-16}$ accuracy across all exponents and radius ratios at a cost of roughly 1\,$\mu$s per sample.
\end{itemize}
The branching thresholds in Fig.~\ref{fig:flow} reflect either computational efficiency or guaranteed error bounds: Chebyshev interpolation amortises its set-up overhead above roughly 150 limb samples per light curve, while the limits $p<0.3$ for the fixed-node rule and $p\le0.2$ for the certified contact expansions mark the regimes beyond which those methods no longer meet the target tolerance $\tau$. The following two sections derive these interior and limb methods in detail.

\section{The interior series} \label{sec:series}

In this section, we derive an infinite series representation for the disk mean $D_\alpha$ of Eq.~(\ref{eq:D}), rearrange its partial sums into an explicit polynomial form, bound the truncation error in closed form, and relate the series to the classical mean-value expansion.

\subsection{Binomial expansion about the occulter centre}

In polar coordinates $(\rho, \phi)$ centred on the occulter, any point on the occulting disk has sky-plane coordinates $(z+\rho\cos\phi,\ \rho\sin\phi)$ with $0\le\rho\le p$, so that its squared distance from the stellar centre is $r^2=z^2+2z\rho\cos\phi+\rho^2$. We factor $1-r^2$ about the occulter centre by defining
\begin{equation}
1-r^2 = w\,(1-\varepsilon),\qquad w=1-z^2,\qquad \varepsilon=\frac{2z\rho\cos\phi+\rho^2}{w}. \label{eq:eps}
\end{equation}
Across the occulting disk, $|\varepsilon|$ is bounded above by $\varepsilon_{\max}$, where
\begin{equation}
\varepsilon_{\max}=\frac{2zp+p^2}{1-z^2}, \label{eq:e}
\end{equation}
and the condition $\varepsilon_{\max}<1$ holds if and only if $z+p<1$. Defining the signed binomial coefficients
\begin{equation}
\beta_m(\alpha)=(-1)^m\binom{\alpha/2}{m}=\frac{(-1)^m}{m!}\prod_{i=0}^{m-1}(\alpha/2-i) , \label{eq:beta}
\end{equation}
the binomial expansion $(1-\varepsilon)^{\alpha/2}=\sum_{m\ge0}\beta_m\varepsilon^m$ converges uniformly over the entire occulting disk whenever $z+p<1$.

\begin{lemma}[Disk moments] \label{lem:moments}
For integer $m\ge 0$,
\begin{equation}
\avg{\varepsilon^m} = v^m\sum_{\substack{l=0\\ l\ \mathrm{even}}}^{m} G_{m,l}\,z^{l}\,p^{2m-l},\qquad
G_{m,l}=\binom{m}{l}\binom{l}{l/2}\frac{2}{2m-l+2}, \label{eq:moments}
\end{equation}
where $v=1/w$. In particular, $\avg{\varepsilon^m}\ge 0$ for all $m$ and all $0\le z<1$, $p>0$.
\end{lemma}

\begin{proof}
Expanding $(2z\rho\cos\phi+\rho^2)^m$ via the binomial theorem and averaging over the disk with area element $\dd A=\rho\,\dd\rho\,\dd\phi$ separates the radial and angular integrals. The angular average of $\cos^l\phi$ equals $\binom{l}{l/2}2^{-l}$ for even $l$ and vanishes for odd $l$, while the radial average of $\rho^{n}$ equals $2p^{n}/(n+2)$.
\end{proof}

\begin{theorem}[Series] \label{thm:series}
For $z\ge0$, $p>0$, $z+p<1$, and $\alpha>0$,
\begin{equation}
D_\alpha(z,p)=w^{\alpha/2}\sum_{m=0}^{\infty}\beta_m(\alpha)\avg{\varepsilon^m}, \label{eq:series}
\end{equation}
and the series converges absolutely. For $0<\alpha<2$, $\beta_m<0$ for every $m\ge1$, so that all terms after the leading term are non-positive.
\end{theorem}

\begin{proof}
Because the binomial expansion converges uniformly on the disk for $|\varepsilon|\le \varepsilon_{\max}<1$, it may be integrated term by term. Since $|\beta_m|$ is non-increasing for $m>\alpha/2$ (Eq.~\ref{eq:ratio} below) and $\avg{|\varepsilon|^m}\le \varepsilon_{\max}^m$, the resulting series of disk averages converges absolutely. When $0<\alpha<2$, every factor $\alpha/2-i$ with $i\ge1$ in Eq.~(\ref{eq:beta}) is negative, yielding $\beta_m=-\tfrac{\alpha}{2}(1-\tfrac{\alpha}{2})\cdots(m-1-\tfrac{\alpha}{2})/m!<0$ for all $m\ge 1$.
\end{proof}

More generally, for any $\alpha>2$ that is not an even integer, the coefficients $\beta_m$ share a uniform sign once $m>\alpha/2$:
\begin{equation}
\operatorname{sgn}\beta_m=(-1)^{\lceil\alpha/2\rceil},\qquad
\frac{|\beta_{m+1}|}{|\beta_m|}=\frac{m-\alpha/2}{m+1}<1\qquad(m>\alpha/2). \label{eq:ratio}
\end{equation}
When $\alpha$ is a non-negative even integer, the series terminates after $m=\alpha/2$. Otherwise, the series is infinite; as shown in Sect.~\ref{sec:noclosed}, $D_\alpha$ then has no closed form in elementary functions, and the series provides its natural analytical and numerical representation.

\subsection{Polynomial form}

Truncating Eq.~(\ref{eq:series}) at order $m=M$ defines the partial sum
\begin{equation}
S_M(z,p;\alpha)=w^{\alpha/2}\sum_{m=0}^{M}\beta_m(\alpha)\avg{\varepsilon^m}, \label{eq:SM}
\end{equation}
which satisfies $D_\alpha=\lim_{M\to\infty}S_M$. Where the exponent $\alpha$ is clear from context, we abbreviate $S_M(z,p;\alpha)$ as $S_M$ and, similarly, write $B_M$ for the error bound $B_M(z,p;\alpha)$ introduced below. Substituting $z^2=1-1/v$ into the disk moments of Eq.~(\ref{eq:moments}) transforms $S_M$ into $w^{\alpha/2}$ multiplied by a polynomial of degree $M$ in $v=1/(1-z^2)$:
\begin{equation}
S_M = w^{\alpha/2}\sum_{j=0}^{M}a_j(p)\,v^{j},\qquad a_j(p)=\sum_{q=0}^{M}A_{jq}\,p^{2q}, \label{eq:poly}
\end{equation}
with numerical coefficients
\begin{equation}
A_{jq}=\sum_{m=\max(j,q)}^{\min(M,2q)}\beta_m\,G_{m,2(m-q)}\binom{m-q}{m-j}(-1)^{m-j}. \label{eq:A}
\end{equation}
The constants $A_{jq}$ are real for any real $\alpha$ and rational for any rational $\alpha$; they depend only on $\alpha$ and $M$ and can therefore be precomputed exactly once and for all. For $\alpha=1$ and $M=3$, for instance, Eq.~(\ref{eq:poly}) reads explicitly
\begin{equation}
S_3=\sqrt{w}\left[1-\frac{p^2}{8}\,(v+v^2)+\frac{p^4}{12}v^2-\frac{p^4}{8}v^3-\frac{p^6}{64}v^3\right]. \label{eq:S3}
\end{equation}
When evaluating a transit light curve at fixed radius ratio $p$, the polynomial coefficients $a_j(p)$ are assembled once per light curve at a cost of $(M+1)^2$ multiply--add operations. Thereafter, each time sample requires only $w=1-z^2$, a single division to form $v=1/w$, a single power evaluation $w^{\alpha/2}$, and a degree-$M$ Horner polynomial evaluation in $v$. Because the coefficients $a_j(p)$ are independent of $z$, they are shared across all points of the light curve, reducing the per-sample calculation to this compact arithmetic kernel.

For quadratic limb darkening, combining Eqs.~(\ref{eq:quad}) and (\ref{eq:poly}) yields the interior flux approximation
\begin{equation}
F \simeq \Lambda_0 + \Lambda_1 z^2 - \sqrt{1-z^2}\,\sum_{j=0}^{M}\tilde a_j\,v^j , \label{eq:final}
\end{equation}
where $\Lambda_0 = 1-p^2\Omega\,[\,1-u_1-u_2-u_2(1-p^2/2)\,]$, $\Lambda_1=-p^2\Omega u_2$, and $\tilde a_j = p^2\Omega(u_1+2u_2)\,a_j(p)$. Equation~(\ref{eq:final}) --- along with its counterpart for any exponent $\alpha>0$ --- retains the exact same functional form across the entire interior domain $0\le z<1-p$, and is evaluated wherever $z\le z_c$ (Corollary~\ref{cor:cut}). In contrast to elliptic-integral formulations, it requires no branch switches or special-case handling at $z=0$ or $z=p$.

\subsection{Error bound and cut-off} \label{sec:bounds}

We now derive a closed-form upper bound on the truncation error of the interior series valid for any transit geometry. Armed with this bound, a single separation cut-off $z_c$ computed once per light curve guarantees any user-specified accuracy tolerance, ensuring that the truncation error remains negligible wherever the series is evaluated.

\begin{theorem}[Truncation error] \label{thm:bound}
Let $z\ge0$, $p>0$, $z+p<1$, $\alpha>0$ not be an even integer, and $M$ be an odd integer satisfying $M+1>\alpha/2$. Then
\begin{equation}
\left|S_M-D_\alpha\right|\le B_M(z,p;\alpha)=\frac{w^{\alpha/2}\,|\beta_{M+1}|\,\avg{\varepsilon^{M+1}}}{1-\varepsilon_{\max}}, \label{eq:bound}
\end{equation}
with $\avg{\varepsilon^{M+1}}$ given by Eq.~(\ref{eq:moments}) and $\varepsilon_{\max}$ by Eq.~(\ref{eq:e}). Furthermore, the remainder $D_\alpha-S_M$ has the uniform sign $(-1)^{\lceil\alpha/2\rceil}$; in particular, for $0<\alpha<2$, $0\le S_M-D_\alpha\le B_M$. For fixed $p$, the bound $B_M$ is a strictly increasing function of $z$ on $[0,1-p)$.
\end{theorem}

The proof of Theorem~\ref{thm:bound} is presented in Appendix~\ref{app:proofbound}.

For quadratic limb darkening, substituting Eq.~(\ref{eq:bound}) into Eq.~(\ref{eq:quad}) bounds the resulting flux error by
\begin{equation}
|\Delta F|\le p^2\,\Omega\,|u_1+2u_2|\,B_M(z,p)\big|_{\alpha=1}, \label{eq:fluxbound}
\end{equation}
while for the general power-law expansion of Eq.~(\ref{eq:law}), the triangle inequality gives
\begin{equation}
|\Delta F|\le\frac{p^2}{2}\,\frac{\sum_i |c_i|\,B_M(z,p)|_{\alpha=\alpha_i}}{\left|\sum_i c_i/(\alpha_i+2)\right|}, \label{eq:fluxbound_gen}
\end{equation}
where any terms with even integer $\alpha_i$ have finite series and therefore contribute no truncation error; evaluated in floating point, they are of course still subject to rounding (Sect.~\ref{sec:numerics}).

\begin{corollary}[Cut] \label{cor:cut}
For a given radius ratio $p$, truncation order $M$, and target flux tolerance $\tau$, let $z_c$ be the largest separation $z\in[0,1-p)$ at which the right-hand side of Eq.~(\ref{eq:fluxbound}) (or Eq.~\ref{eq:fluxbound_gen}) does not exceed $\tau$. Then the truncated series incurs a flux error of at most $\tau$ for all $z\in[0,z_c]$.
\end{corollary}

Because $B_M$ increases monotonically with $z$, the cut-off $z_c$ is found once per light curve via a simple monotone root search on a closed-form algebraic expression. Likewise, because $B_M$ increases with $p$ at fixed $z$, the guaranteed reach $z_c$ decreases as the occulter becomes larger.

For $z\le z_c$, flux derivatives could alternatively be obtained by differentiating $S_M$ term by term, noting that $\dd v/\dd z=2zv^2$ and that each coefficient $a_j(p)$ is a polynomial in $p^2$. However, because Theorem~\ref{thm:bound} bounds the truncation error of $S_M$ itself rather than that of its derivative, the exact closed-form expressions of Sect.~\ref{sec:derivs}, Eqs.~(\ref{eq:dPin})--(\ref{eq:dFdc}), are preferred for the derivatives with respect to $z$, $p$, and $c_i$ whenever machine-precision gradients are required; only the derivative with respect to a free exponent, Eq.~(\ref{eq:dFdalpha}), which has no such closed form, is taken from the series.

\subsection{Relation to the mean-value expansion} \label{sec:meanvalue}

The binomial expansion of Sect.~\ref{sec:series} is not the only natural way to organise the interior flux series. Regrouping its terms by powers of the radius ratio $p$ connects the series to a classical theorem of potential theory---the mean-value expansion of a disk average---and demonstrates that the low-order approximations reviewed in Sect.~\ref{sec:intro} arise as its leading truncations. While our numerical algorithm relies exclusively on the binomial truncation $S_M$, this alternative organisation explains why those low-order approximations succeed, establishes their regime of validity, and clarifies how our polynomial truncation differs from theirs.

Instead of truncating by the binomial order $m$, one may regroup the terms of Eq.~(\ref{eq:series}) by powers of $p^2$. Setting $l=2(m-n)$ in Eq.~(\ref{eq:moments}), the contribution of homogeneous order $p^{2n}$ is
\begin{equation}
T_n=w^{\alpha/2}\,p^{2n}\sum_{m=n}^{2n}\beta_m\,G_{m,2(m-n)}\,z^{2(m-n)}\,v^{m} . \label{eq:Tn}
\end{equation}
The absolute convergence established in Theorem~\ref{thm:series} justifies this rearrangement, and each term $T_n$ ($n\ge1$) inherits the uniform sign of $\beta_m$ ($m\ge1$). More generally, for any function $f$ that is real-analytic on the occulting disk, the Taylor expansion of its disk average $\avg{f}$ in powers of $p^2$ is given by the classical mean-value series
\begin{equation}
\avg{f}=\sum_{n=0}^\infty\frac{(p^2/4)^n}{n!\,(n+1)!}\,\Delta^n f\big|_{\mathrm{centre}}, \label{eq:pizzetti}
\end{equation}
where $\Delta=\partial^2/\partial X^2+\partial^2/\partial Y^2$ is the two-dimensional Laplacian in sky-plane Cartesian coordinates $(X,Y)$, and $\Delta^n f|_{\mathrm{centre}}$ denotes the $n$-th iterated Laplacian evaluated at the centre of the occulter. Equation~(\ref{eq:pizzetti}) is the two-dimensional disk analogue of the spherical mean-value formula of \citet{Pizzetti1909} (see also \citealt{CourantHilbert1962}). Setting $f=(1-r^2)^{\alpha/2}$, uniqueness of power-series coefficients implies that the $n$-th term of Eq.~(\ref{eq:pizzetti}) is identically $T_n$. Explicitly, the iterated Laplacians follow from the recurrence action of $\Delta$ on powers of $1-r^2$,
\begin{equation}
\Delta\,(1-r^2)^{\theta}=4\theta(\theta-1)\,(1-r^2)^{\theta-2}-4\theta^2\,(1-r^2)^{\theta-1}, \label{eq:lap}
\end{equation}
valid for any real exponent $\theta$; repeated application of Eq.~(\ref{eq:lap}) generates $T_n$ to any desired order. For $\alpha=1$, this expansion through $O(p^6)$ reads
\begin{align}
D_1=\sqrt{w}\,\Bigg[\,&1-\frac{p^2}{8}\big(v+v^2\big)+\frac{p^4}{192}\big(v^2+6v^3-15v^4\big) \nonumber\\
&-\frac{p^6}{1024}\big(v^3+15v^4-105v^5+105v^6\big)+O\big(p^8\big)\Bigg]. \label{eq:lowmu}
\end{align}

A comparison of Eqs.~(\ref{eq:S3}) and (\ref{eq:lowmu}) illustrates how the two expansions organise the same underlying terms differently, agreeing completely only through order $p^2$. Whereas the partial sum $S_M$ truncates by the power $m$ of $\varepsilon$, Eq.~(\ref{eq:lowmu}) truncates by the power of $p$. Because the $m$-th disk moment $\avg{\varepsilon^m}$ spans powers from $p^{m}$ to $p^{2m}$ (Eq.~\ref{eq:moments}), the full coefficient of $p^{2n}$ is assembled in $S_M$ only once $M\ge2n$. Thus, at $M=3$, the coefficient of $p^4$ in $S_3$ is partially formed as $(2v^2-3v^3)/24$, reaching its complete form $(v^2+6v^3-15v^4)/192$ for $M\ge 4$; similarly, the coefficient of $p^6$ reaches its complete form for $M\ge 6$. As the truncation order increases, both series converge to the same limit, $D_1$.

The Pizzetti mean-value series in Eq.~(\ref{eq:pizzetti}) unifies several well-known low-order approximations discussed in Sect.~\ref{sec:intro}. For $\alpha=1$, the leading ($n=0$) term $\sqrt{w}=\mu(z)$ is simply the stellar intensity evaluated at the occulter centre, as adopted by \citet{Deeg2001} and \citet{Heller2019}. To identify the $n=1$ correction, let $I(z)$ denote the specific intensity at the occulter centre ($r=z$), and let $\Delta I(z)=\bigl[\dd^2I/\dd r^2+r^{-1}\,\dd I/\dd r\bigr]_{r=z}$ be its radial Laplacian evaluated there (which for $I=(1-r^2)^{\alpha/2}$ reduces to Eq.~\ref{eq:lap} with $\theta=\alpha/2$ at $r=z$). Retaining the first two terms of Eq.~(\ref{eq:pizzetti}), $I(z)+\tfrac{p^2}{8}\Delta I(z)$, recovers the first-order Rossiter--McLaughlin intensity expansion of \citet[their Eq.~A10]{Ohta2005}. Specialised to the power-2 profile $I=1-c(1-\mu^\alpha)$, these same two terms reproduce the exact analytical form of the \texttt{qpower2} algorithm \citep[their Eqs.~7--9]{MaxtedGill2019qpower2}. Likewise, when applied to the point-source microlensing magnification, the partial sums through $n\le2$ correspond precisely to the quadrupole and hexadecapole finite-source approximations. In contrast, the annular-average small-planet approximation of \citet{MandelAgol2002} is not a truncation of Eq.~(\ref{eq:pizzetti}): it shares the leading term, but its $O(p^2)$ correction, $\tfrac{p^2}{6}\,[I''(z)+2I'(z)/z]$, differs from the mean-value correction $\tfrac{p^2}{8}\,[I''(z)+I'(z)/z]$ (primes denote radial derivatives). Where we state that our expansion recovers the small-planet approximation, we therefore refer to its centre-intensity form \citep{Deeg2001,Heller2019}.

Truncating by powers of $p$ rather than by binomial order $m$ defines a second, distinct family of series approximations. In an online supplement,\footnote{\label{fn:supplement}\url{https://github.com/hippke/pizzetti/tree/main/docs/proofs} (file \texttt{supplement.pdf}), which also provides self-contained pedagogical expositions of all mathematical proofs in this paper.} we present two proven error bounds for this $p$-truncated family: a two-sided mean-value remainder theorem following \citet{Pizzetti1909}, and a bound valid all the way to second contact that exploits the uniform sign of $T_n$. Because binomial truncation $S_M$ proves more compact and accurate at high $z$, we adopt $S_M$ throughout the remainder of this paper.

\section{Ingress, egress and second contact} \label{sec:contact}

For separations $z > z_c$, the occulter either approaches or straddles the stellar limb. In this section, we first describe the non-analytic behaviour of the flux at second contact (Sect.~\ref{sec:secondcontact}), which every limb method must reproduce. We then present our default limb method, a fixed-node quadrature rule for the limb integral together with Chebyshev interpolants constructed from it (Sect.~\ref{sec:trap}). Finally, we summarise series expansions about first and second contact, which carry a proven error bound and are available on request (Sect.~\ref{sec:contactexp}).

\subsection{Behaviour at second contact} \label{sec:secondcontact}

Second contact corresponds to a unit argument ($k=1$ or $\kappa=1$) in the Gauss hypergeometric functions of Eqs.~(\ref{eq:ingress}) and (\ref{eq:interiorhyp}). At the unit argument, a Gauss hypergeometric function ${}_2F_1(\hat a,\hat b;\hat c;1-y)$ with positive parameter excess $\nu=\hat c-\hat a-\hat b>0$ remains finite as $y\to 0^+$ but is non-analytic: as a function of $y$, it decomposes into a regular power series plus $y^\nu$ times a second power series. When $\nu$ is not an integer, this decomposition is given by the connection formula \citep[15.8.4]{DLMF}:
\begin{equation}
\begin{aligned}
{}_2F_1(\hat a,\hat b;\hat c;1-y)&=y^\nu\,\frac{\Gamma(\hat c)\Gamma(-\nu)}{\Gamma(\hat a)\Gamma(\hat b)}\,{}_2F_1(\hat c-\hat a,\hat c-\hat b;1+\nu;y)\\
&+\frac{\Gamma(\hat c)\Gamma(\nu)}{\Gamma(\hat c-\hat a)\Gamma(\hat c-\hat b)}\,{}_2F_1(\hat a,\hat b;1-\nu;y).\\
\end{aligned} \label{eq:conn}
\end{equation}
When $\nu$ is an integer, the two series merge into a finite polynomial in $y$ plus $y^\nu\ln y$ times a power series \citep[15.8.10]{DLMF}. For the Gauss functions in Eqs.~(\ref{eq:ingress}) and (\ref{eq:interiorhyp}), the parameter excess is $\nu=\tfrac{\alpha+3}{2}+j$, which is an integer if and only if $\alpha$ is an odd integer. The flux therefore contains, on both sides of second contact, a non-analytic term proportional to $y^{(\alpha+3)/2}$ (with $y'=1-\kappa$ in place of $y=1-k$ inside the disk), multiplied by $\ln y$ when $\alpha$ is an odd integer. Every limb method must reproduce this behaviour, which limits the reach of the interior series (Sect.~\ref{sec:discussion}).

\subsection{A fixed-node rule for the limb integral} \label{sec:trap}

Our default route to the limb flux (Sect.~\ref{sec:strategy}) avoids hypergeometric functions altogether. Across the stellar limb ($1-p<z<1+p$), we introduce an angular variable $\vartheta\in[0,\pi/2]$ along the occulter's rim via $1-s=x\cos^2\vartheta$, with $x$ defined in Eq.~(\ref{eq:vars}), so that $\vartheta=0$ at the inner endpoint of the occulted arc ($s=s_-=1-x$) and $\vartheta=\pi/2$ where the rim intersects the stellar limb ($s=1$). Because $s-s_-=x\sin^2\vartheta$ and $s_+-s=4zp\,(1-k\sin^2\vartheta)$, this substitution transforms Eq.~(\ref{eq:P1d}) into a complete integral of Legendre type, avoiding any need to split the integration interval or evaluate incomplete integrals. A subsequent hyperbolic substitution, $\tan\vartheta=\sinh\beta$, maps the integration domain onto the half-line $0\le\beta<\infty$:
\begin{equation}
\begin{aligned}
P_\alpha&=-\frac{2\sqrt{k}\,x^{\alpha/2+1}}{\alpha+2}\,\mathcal K(y;x),\\
\mathcal K(y;x)&=\int_0^{\pi/2}\frac{\cos^{\alpha+3}\vartheta}{\sqrt{1-k\sin^2\vartheta}}\left[1+\frac{p^2-z^2}{1-x\cos^2\vartheta}\right]\dd\vartheta\\
&=\int_0^{\infty}\frac{\cosh^{-(\alpha+3)}\beta}{\sqrt{1+y\sinh^2\beta}}
\left[1+\frac{(p^2-z^2)\cosh^2\beta}{\cosh^2\beta-x}\right]\dd\beta,
\end{aligned} \label{eq:J}
\end{equation}
with $y=1-k$ as in Eq.~(\ref{eq:vars}). Here we view $\mathcal K(u;w)$ as a two-parameter integral whose arguments take the values $u=y$ and $w=x$ along the light curve; the singular decomposition below evaluates this same integral at transformed arguments $(u,w)$ while keeping $p^2-z^2$ fixed at its physical value. The variable $\beta$ corresponds to Bartky's transformation \citep{Bartky1938}, which underpins Bulirsch's iterative algorithms for complete elliptic integrals \citep{Bulirsch1965a,Bulirsch1965b,Bulirsch1969,Bulirsch1969a}. Crucially, for any modulus $k\in(0,1]$, the branch points of $(1+y\sinh^2\beta)^{-1/2}$ lie on the horizontal line $\mathrm{Im}\,\beta=\pi/2$, as do those of $\cosh^{-(\alpha+3)}\beta$, ensuring that the integrand remains analytic within a strip of fixed half-width all the way to both contacts. We do not use Bartky's transformation itself, a Landen-type transformation of the modulus that has no counterpart for non-integer powers of $\cos\vartheta$; instead, the uniform trapezoid rule on the grid $\beta_n=nh$ exploits this uniform analyticity directly: its discretisation error decays exponentially as $\exp(-\pi^2/h)$, uniformly in $z$. The only singularities closer to the real axis are the simple poles at $\cosh^2\beta=x$, located at $\beta=\pm\mathrm{i}\arccos\sqrt{x}$, whose contribution to the discretisation error is known in closed form from their Cauchy residues and is subtracted explicitly. Because the quadrature nodes $\beta_n$ are independent of $z$, the exponent $\alpha$ enters solely through the node weights $w_n\cosh^{-(\alpha+3)}\beta_n$, which are precomputed once per exponent. Evaluating a limb sample then requires only one square root and one division per node---shared across all exponents of a limb-darkening law---followed by a single dot product per exponent. With step size $h=0.2$ and 55--70 nodes, this fixed-node rule reproduces Green's-theorem quadrature to $10^{-15}$ in normalised flux.

For an occulter lying inside the stellar disk within the transition band ($z_c<z<1-p$, where $k>1$ and $y<0$), the integrand of Eq.~(\ref{eq:J}) has a branch point at $\sinh\beta=(-y)^{-1/2}$ on the positive real axis, beyond which the square root becomes imaginary. $P_\alpha$ is then given by Eq.~(\ref{eq:J}) with $\mathcal K$ replaced by the real part of its boundary value as $y$ approaches the negative real axis from below, $\mathrm{Re}\,\mathcal K(y-\mathrm{i}0)\equiv\lim_{\delta\to0^+}\mathrm{Re}\,\mathcal K(y-\mathrm{i}\delta)$; since the boundary values from above and below are complex conjugates, both have the same real part. To keep the integration path away from the branch point, we shift the contour into the upper half-plane via $\tan\vartheta=\sinh(\beta+\mathrm{i}\gamma)$, with $\gamma\in\{0.5,0.65,0.8\}$ chosen once per light curve so that the contour keeps a distance of at least 0.1 from the poles at $\cosh^2\beta=x$, whose residue contributions are again subtracted in closed form. The integrand then remains analytic within a strip of half-width $\min(\gamma,\pi/2-\gamma)$ about the contour, narrower than on the limb, so the trapezoid rule still converges exponentially if the step is reduced to $h=0.1$ ($h=0.07$ for $\gamma=0.8$ and exponents $\alpha>1.6$). The complex node values $\sinh^2(\beta_n+\mathrm{i}\gamma)$ and $\cosh^2(\beta_n+\mathrm{i}\gamma)$ and the complex weights are precomputed once per exponent, and the per-sample complex square root and division are written out in real arithmetic on their real and imaginary parts, costing two real square roots and three divisions per node.

Equation~(\ref{eq:J}) also yields a direct integral decomposition at second contact. For fixed $p$, the separation $z$---and hence $x$ and $p^2-z^2$---is an analytic function of $y$ in a neighbourhood of $y=0$ (Eq.~\ref{eq:vars} solved for $z$ at $k=1-y$), so that along the transit chord the integral depends on $y$ alone, $\mathcal K(y)\equiv\mathcal K(y;x(y))$. Exactly like a Gauss function at unit argument (Eq.~\ref{eq:conn}), $\mathcal K(y)$ decomposes into a component that is analytic at second contact and a non-analytic singular component,
\begin{equation}
\mathcal K(y)=\mathcal K_{\rm reg}(y)+y^{\nu}\,\mathcal K_{\rm sing}(y),\qquad \nu=\tfrac{\alpha+3}{2}, \label{eq:Kdec}
\end{equation}
where both $\mathcal K_{\rm reg}$ and $\mathcal K_{\rm sing}$ are analytic functions of $y$ around $y=0$; because the prefactor of $P_\alpha$ in Eq.~(\ref{eq:J}) is likewise analytic there, these two functions are the direct integral counterparts of the regular and singular series of the contact expansion about second contact (Sect.~\ref{sec:contactexp}). Notably, $\mathcal K_{\rm sing}$ need not be extracted from a hypergeometric series: it is given by the very same integral evaluated at the complementary modulus,
\begin{equation}
\mathcal K_{\rm sing}(y)=-\frac{\mathcal K\!\left(k;\,-xy/k\right)}{k^{\nu}\sin\pi\nu}, \label{eq:conn_int}
\end{equation}
obtained by replacing the first argument $y$ in Eq.~(\ref{eq:J}) with $k=1-y$ and the second argument $x$ with $-xy/k$, while holding $p^2-z^2$ at its physical value for the given separation $z$. The regular component then follows by subtraction as $\mathcal K_{\rm reg}(y)=\mathcal K(y)-y^\nu\mathcal K_{\rm sing}(y)$. When $\alpha$ is an odd integer, $\nu$ is an integer, the factor $y^\nu$ is replaced by $y^\nu\ln y$, and $\sin\pi\nu$ is replaced by $(-1)^\nu\pi$. Equation~(\ref{eq:conn_int}) represents the integral analogue of the hypergeometric connection formula in Eq.~(\ref{eq:conn}); inside the stellar disk ($y<0$), the flux follows from the same two analytic functions via $\mathrm{Re}\,\mathcal K(y-\mathrm{i}0)=\mathcal K_{\rm reg}(y)+\cos(\pi\nu)\,|y|^\nu\mathcal K_{\rm sing}(y)$. Because $\mathcal K_{\rm reg}$, $\mathcal K_{\rm sing}$, and $P_\alpha/k^\nu$ near first contact are smooth and analytic across their respective domains, each can be approximated to $10^{-15}$ accuracy by a Chebyshev interpolant of degree 14--18 constructed from roughly 70 evaluations of the trapezoid rule per light curve. Their set-up requires only tens of microseconds and involves no hypergeometric series; unlike the contact expansions of Sect.~\ref{sec:contactexp}, whose coefficient tables take milliseconds to assemble and whose auxiliary $j$-series limits them to $p\le0.2$, the interpolants therefore remain valid up to $p<0.3$. Near $y\to 1-1/(4p^2)$ (where the occulter's rim crosses the stellar centre), $\mathcal K_{\rm reg}$ and $\mathcal K_{\rm sing}$ develop a singularity, so the interior interpolant is terminated at $y=\max\{-1,\,0.3\,[1-1/(4p^2)]\}$; any transition-band samples further inward (which at the default tolerance occur only for $p\gtrsim0.25$) are evaluated by the shifted-contour trapezoid rule directly. Likewise, exponents within $\pm0.013$ of an odd integer, where the factor $1/\sin\pi\nu$ amplifies floating-point round-off, bypass interpolation and evaluate the direct trapezoid rule. We compare the accuracy and computational cost of the fixed-node rule and its interpolants against the contact expansions in Sect.~\ref{sec:numerics} and Table~\ref{tab:trap}.

\subsection{Expansions about the contacts and a proven bound} \label{sec:contactexp}

Although the fixed-node quadrature rule of Sect.~\ref{sec:trap} achieves $10^{-15}$ precision, its accuracy is established numerically rather than by a formal remainder theorem. To obtain a limb method with a mathematically guaranteed error bound, we return to the single-index hypergeometric expansions of Eqs.~(\ref{eq:ingress}) and (\ref{eq:interiorhyp}). For a fixed radius ratio $p$, the separation $z$ is an algebraic function of the modulus $k$, rendering every factor in these representations analytic in $k$ once the leading branch-point singularities are removed. Factoring out the singular terms $k^{(\alpha+3)/2}$ at first contact and $y^{(\alpha+3)/2}$ (or $y^{(\alpha+3)/2}\ln y$ for odd integer $\alpha$; Sect.~\ref{sec:secondcontact}) at second contact, and expanding the remaining factors as power series about first contact ($k=0$) and about second contact on both the exterior ($y=0$) and interior ($y'=0$) sides, yields three local contact expansions. In particular, the expansion about $k=0$ immediately shows that the transit flux deficit vanishes at first contact as $(1+p-z)^{(\alpha+3)/2}$. Like the interior series of Sect.~\ref{sec:series}, these contact expansions are purely elementary: each reduces to a polynomial in an algebraic function of $z$, multiplied by at most a single fractional power and a logarithm, whose coefficients depend solely on $p$ and $\alpha$ and are generated once per light curve via algebraic power-series recurrences. When truncated at degree 32 in the local expansion variable and at $J\le200$ terms in the auxiliary index $j$, the three expansions reproduce the transit flux across the limb and transition band to within a maximum error of $1.1\times10^{-15}$ for all $0.001\le p\le0.2$, requiring 0.1--1.7\,ms of set-up per light curve and 49--81\,ns per sample; for $p>0.2$, the geometric series in $j$ converges too slowly to remain competitive.

To endow these expansions with an explicit, rigorous error bound, we partition the limb and transition domain into five to seven subintervals and construct a low-degree polynomial approximation on each piece. On every subinterval, the truncation remainders of both the outer $j$-series and the inner power series are bounded in closed form using Cauchy's integral estimates paired with explicit complex majorants. This procedure certifies every piecewise polynomial to the default tolerance $\tau=10^{-9}$ for all $p\le0.2$ (and to $\tau=10^{-12}$ for $p\le0.15$). Combined with the interior series bound of Theorem~\ref{thm:bound}, these certified piecewise expansions evaluate the entire transit light curve with a mathematically proven error bound. In numerical benchmarks against 40-digit reference integrations across 355 certified pieces, no piece exceeded its theoretical bound, with actual maximum errors ranging between 0.56 and 0.98 of the certified limit. Because constructing and certifying the piecewise majorants adds 5--64\,ms of set-up overhead per light curve, our software implementation employs the fixed-node rule of Sect.~\ref{sec:trap} by default and provides the certified piecewise expansions as an optional mode. Full derivations of the contact recurrences, the piecewise majorants, the remainder proofs, and the corresponding numerical benchmarks are presented in the online supplement (\url{https://github.com/hippke/pizzetti/tree/main/docs/proofs}, file \texttt{supplement.pdf}).

During an iterative fit or MCMC sampling run, the coefficients of the Chebyshev interpolants of Eq.~(\ref{eq:Kdec}), the fixed-order contact expansions, and the certified piecewise polynomials depend on both $p$ and the limb-darkening exponents $\alpha_i$. Consequently, they are rebuilt whenever those parameters vary---requiring tens of microseconds per light curve for the interpolants and milliseconds for the contact series---whereas if $p$ and $\alpha_i$ are held fixed across a chain, this set-up is performed only once. By contrast, the interior cut-off $z_c$ can be determined once per chain even when $p$ is sampled as a free parameter, provided $p$ admits a known upper bound, as is standard when fitting an observed transit whose depth constrains the radius ratio. Because the truncation bound $B_M$ increases monotonically with $p$ at fixed $z$ (Sect.~\ref{sec:bounds}), evaluating $z_c$ once at the maximum admissible value of $p$ (and, for the quadratic law, at the maximum physical limb-darkening weight $\Omega|u_1+2u_2|=3$) guarantees the target tolerance $\tau$ for every smaller radius ratio visited by the sampler.

\section{Numerical verification and cost} \label{sec:numerics}

In this section, we introduce our software implementations, benchmark the interior series and the fixed-node limb rule against arbitrary-precision numerical integrations, compare the actual truncation errors with the theoretical bound of Eq.~(\ref{eq:bound}), measure computational runtimes, and evaluate the impact on Bayesian parameter inference.

\subsection{Software} \label{sec:software}

We implemented the methods of Sects.~\ref{sec:strategy}--\ref{sec:contact} in the open-source Python/Numba package \texttt{pizzetti}, publicly available at \url{https://github.com/hippke/pizzetti}. It follows the decision flow of Fig.~\ref{fig:flow} with a default tolerance of $\tau=10^{-9}$, evaluating limb samples with the fixed-node rule or its Chebyshev interpolants unless the certified contact expansions are requested, and offers a \texttt{batman}-like interface for computing transit light curves from orbital parameters. Unless stated otherwise, all \texttt{pizzetti} results below use these default settings. The same repository also provides a native Julia implementation, \texttt{Pizzetti.jl}, implementing identical algorithms and, in addition, the exact partial derivatives with respect to $z$, $p$, and the limb-darkening coefficients of Sect.~\ref{sec:derivs}; evaluating a complete quadratic-law flux gradient via these expressions requires approximately 150\,ns per sample. We discuss further features of both implementations in Sect.~\ref{sec:discussion}.

\subsection{Accuracy of interior expansion}

For $z < z_c$, we compute reference values of the disk average $D_\alpha$ from the one-dimensional Green's-theorem line integral of Eq.~(\ref{eq:ref}), which we evaluate via adaptive quadrature to 30--80 significant digits using the arbitrary-precision library \texttt{mpmath} \citep{mpmath}. For $\alpha=1$, these arbitrary-precision benchmarks agree with a double-precision evaluation of the analytical elliptic-integral solution \citep{MandelAgol2002,Agol2020} to within $10^{-12}$ in $D_1$, corresponding to $10^{-16}$ in $p^2D_1$. Both the truncated series $S_M$ and the error bounds $B_M$ were evaluated in the same arbitrary-precision arithmetic using the exact rational coefficients $A_{jq}$.

Table~\ref{tab:bound} compares the true truncation errors of $S_{11}$ against the upper bound $B_{11}$ of Theorem~\ref{thm:bound}; i.e.\ for $M=11$. Across $z\le0.95(1-p)$, the theoretical bound exceeds the true error by a factor of only 1.01 to 1.6, and at $z=0.99(1-p)$ by a factor of at most 4.9. Across a grid of 61 equally spaced separations $z\in[0,0.999(1-p)]$ for $p=0.0092$, 0.1, and 0.2 at truncation orders $M=5$ and $M=11$, every truncation residual was non-negative and strictly below $B_M$, with a maximum error-to-bound ratio of 0.99998. Likewise, for the exponents $\alpha=\tfrac12$, $0.6$, $\tfrac32$, and $\tfrac52$ (Table~\ref{tab:powers}), the bound was satisfied everywhere with bound-to-error ratios between 1.01 and 1.73, and the sign of the remainder matched Theorem~\ref{thm:bound} in every case.

Table~\ref{tab:zcut} reports the separation cut-off $z_c$ from Corollary~\ref{cor:cut} for tolerances of $10^{-8}$ and $10^{-10}$ in the law-independent quantity $p^2D_1$ (while our software implementation uses a default tolerance of $\tau=10^{-9}$ directly in normalised flux). Because physical quadratic limb-darkening coefficients satisfy $\Omega|u_1+2u_2|\le3$, tolerances of $10^{-8}$ and $10^{-10}$ in $p^2D_1$ translate to normalised flux errors of at most $3\times 10^{-8}$ and $3\times 10^{-10}$. Table~\ref{tab:coverage} translates $z_c$ into the fraction of the total in-transit duration ($z<1+p$) covered by the interior series, both for a central transit ($b=0$) and averaged over impact parameters drawn uniformly from $[0,1+p)$.

For an Earth-sized planet transiting a Sun-like star ($p=0.0092$), the $M=11$ series covers 98.1\,\% of a central transit and 96.2\,\% when averaged over impact parameters, nearly matching the 98.2\,\% and 96.4\,\% durations of the complete interior phase ($z\le 1-p$). For a Jupiter-sized planet ($p=0.1$), the $M=11$ series covers 77\,\% of a central transit and 60\,\% on average; raising the truncation order to $M=21$ extends the cut-off $z_c$ from $0.943\,(1-p)$ to $0.979\,(1-p)$.

Floating-point round-off errors in the double-precision Horner evaluation of Eq.~(\ref{eq:poly}), measured against an arbitrary-precision evaluation of the identical degree-$M$ polynomial, remain below $5\times10^{-17}$ in $p^2D_1$ across the entire interior domain for all $0.001\le p\le0.5$.

For Claret's four-parameter law, $I(\mu)=1-\sum_{n=1}^{4}d_n(1-\mu^{n/2})$, with coefficients $(d_1,d_2,d_3,d_4)=(0.60,-0.20,0.30,-0.10)$ (corresponding to exponents $\alpha_i \in \{0,\tfrac12,1,\tfrac32,2\}$) and an Earth--Sun analogue ($p=0.00916$, $b=0$), we specifically examined three limiting regimes: $z\to0$, $z\to p$, and $z\to1-p$. Near $z\to 0$ and $z\to p$ --- where elliptic-integral formulations require special-case branches --- the error of our polynomial series remains at machine round-off level. As $z\to1-p$, the interior series error remains below $10^{-9}$ up to the cut-off $z_c=0.9879$. Beyond $z_c$, the limb methods of Sect.~\ref{sec:contact} take over with residuals of $\approx 10^{-15}$, whereas \texttt{batman}'s numerical integration error in this regime reaches $\approx 10^{-6}$.

\begin{figure*}[t]
\centering
\includegraphics[width=\textwidth]{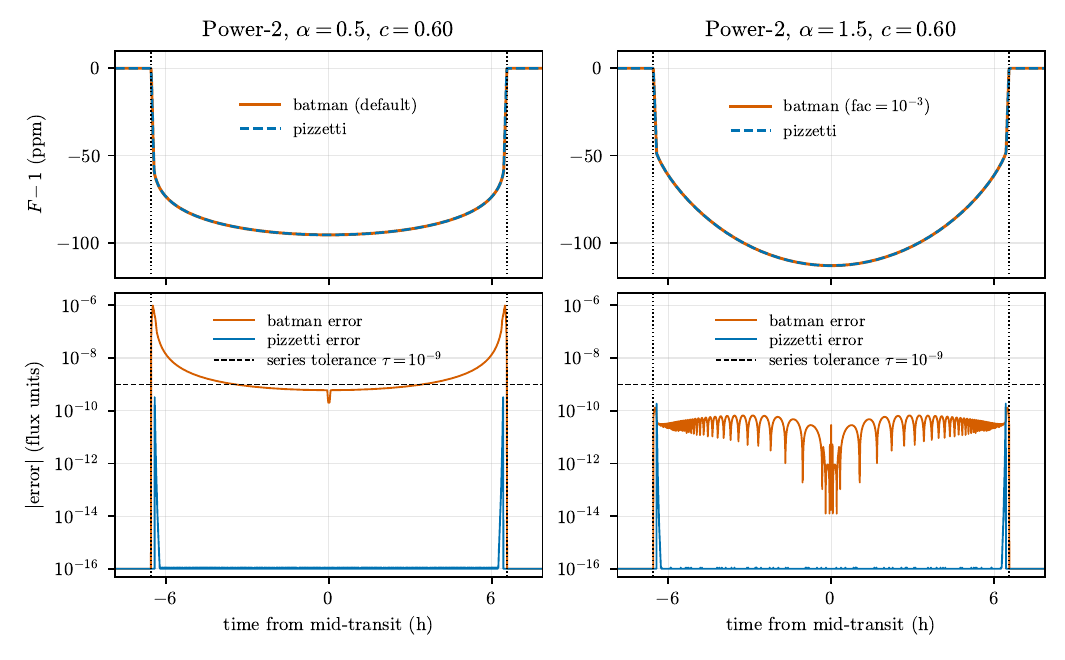}
\caption{Transit light curves and numerical residuals for the power-2 limb-darkening law, $I(\mu)=1-c(1-\mu^{\alpha})$, with $c=0.60$, shown for $\alpha=\tfrac12$ (left) and $\alpha=\tfrac32$ (right). The transit geometry represents an Earth--Sun analogue: $p=R_\oplus/R_\odot=0.00916$, $a/R_\star=215.0$, $P_{\rm orb}=365.25$\,d, and inclination $90^\circ$ ($b=0$). The horizontal axis spans from $0.1\,T_{\rm dur}$ before first contact to $0.1\,T_{\rm dur}$ after fourth contact ($\pm0.6\,T_{\rm dur}$, or $\approx\pm7.9$\,h), where $T_{\rm dur}$ is the total transit duration; vertical dotted lines mark first and fourth contact at $\pm T_{\rm dur}/2$. \emph{Top:} relative flux deficit, $F-1$, in ppm, comparing \texttt{batman} (orange, solid) and \texttt{pizzetti} (blue, dashed). Because \texttt{batman}'s default step-size determination fails to converge for $\alpha=\tfrac32$, \texttt{batman} is run in the right panel with a manually specified step factor $\mathrm{fac}=10^{-3}$ (its only non-default setting). \emph{Bottom:} The absolute flux residual relative to the reference integration for \texttt{batman} (orange) and \texttt{pizzetti} (blue), on a logarithmic axis. The horizontal dashed line indicates the prescribed interior series tolerance $\tau=10^{-9}$. For $\alpha=\tfrac12$, \texttt{batman}'s error reaches $\approx 10^{-6}$ near the contacts, whereas \texttt{pizzetti}'s error never exceeds $3.3\times10^{-10}$, peaking at the transition $z_c$ just inside second and third contact. For $\alpha=\tfrac32$, \texttt{pizzetti}'s maximum error is $1.9\times10^{-10}$ and \texttt{batman}'s (with $\mathrm{fac}=10^{-3}$) is $1.3\times10^{-10}$. The reference curve is computed via \texttt{pizzetti}'s Green's-theorem quadrature with both the interior series and contact expansions disabled; for both exponents, it agrees with a 30-digit \texttt{mpmath} integration to $\sim10^{-16}$.}
\label{fig:power2}
\end{figure*}

As a second test case, we examine the power-2 limb-darkening law, $I(\mu)=1-c(1-\mu^{\alpha})$. Figure~\ref{fig:power2} displays complete transit light curves and their numerical residuals for $c=0.60$ with $\alpha=\tfrac12$ (left) and $\alpha=\tfrac32$ (right) for the same Earth--Sun geometry. Under its default integration settings, \texttt{batman} reproduces the $\alpha=\tfrac12$ light curve only to $\approx 10^{-6}$. For $\alpha=\tfrac32$, \texttt{batman}'s automatic step-size heuristic fails to converge altogether; when run with a manually tuned step factor of $\mathrm{fac}=10^{-3}$, it achieves a maximum error of $1.3\times10^{-10}$. By contrast, \texttt{pizzetti} remains within $3.3\times10^{-10}$ of the exact reference across the entire transit for both exponents, with its largest residual occurring at $z_c$, where the interior series reaches its prescribed tolerance.

\subsection{Accuracy of the fixed-node rule}

Table~\ref{tab:trap} presents the benchmark for the fixed-node trapezoid rule of Sect.~\ref{sec:trap} and its Chebyshev interpolants. Both agree with the 40-digit reference to $\le6\times10^{-16}$ across all tested laws and radius ratios. The direct trapezoid rule requires no set-up and takes 170--300\,ns per limb sample (4--6.5 times faster than Green's-theorem quadrature), whereas the Chebyshev interpolants require only 38--57\,$\mu$s per light curve to construct (2--30 times faster than building the hypergeometric tables of the contact expansions) and 33--51\,ns per sample to evaluate (slightly faster than the fixed-order contact expansions). Accordingly, \texttt{pizzetti} employs the direct trapezoid rule for light curves with fewer than 150 limb samples and the Chebyshev interpolants otherwise; the contact expansions remain selectable, and their certified piecewise form (Sect.~\ref{sec:contactexp}) provides the sole limb path with a mathematically proven error bound.

\subsection{Cost} \label{sec:cost}

Table~\ref{tab:timing} compares single-threaded execution times across $10^6$ interior samples drawn uniformly on $[0,z_c]$ for quadratic limb darkening with $(u_1,u_2)=(0.4,0.25)$. We benchmarked four implementations: (1) our polynomial series in Eq.~(\ref{eq:final}) at $M=11$, compiled with \texttt{numba} using AVX2 SIMD vectorisation; (2) an AVX2-vectorised elliptic-integral closed form using Bulirsch's algorithm at a fixed five iterations, taken from the development version of \texttt{Pandora} \citep{HippkeHeller2022}; (3) a scalar closed form with an adaptive early-exit Bulirsch loop; and (4) the C implementation of the quadratic law in \texttt{batman} \citep{Kreidberg2015batman}. Across the test grid, the maximum flux difference between the $M=11$ series and the exact closed form was $2.3\times10^{-9}$ for $p=0.0092$ and $7.0\times10^{-9}$ for $p=0.1$, well within the theoretical bound of Eq.~(\ref{eq:fluxbound}). Per interior sample, the series requires just one square root, one division, and $\approx 15$ elementary multiply--add operations. In contrast, the vectorised closed form requires $\approx 14$ square roots and divisions (spanning five Bulirsch iterations plus their algebraic set-up) alongside $\approx 90$ further arithmetic operations. Consequently, the interior series achieves an approximately twelve-fold speed-up over the vectorised elliptic-integral code.

Across a complete quadratic-law transit, the remaining limb samples with $z_c<z<1+p$ are evaluated with the closed-form solution, whose per-sample cost is essentially identical near the limb and in the interior. For a central transit ($b=0$), these limb samples constitute a fraction $1-z_c/(1+p)$ of the in-transit points. For uniform time cadence and impact parameters distributed uniformly in $[0,1+p)$, the in-transit samples populate the disk of radius $1+p$ uniformly in area, so the limb fraction becomes $1-z_c^2/(1+p)^2$; in the limit $z_c\to1-p$, this areal fraction approaches $4p/(1+p)^2$, which is twice the central-transit fraction $2p/(1+p)$. Because our vectorised implementation evaluates the interior polynomial across the entire array before overwriting the subset $z>z_c$ via the closed form, the net full-transit speed-up over the pure closed form is approximately $\left[t_{\rm s}/t_{\rm c}+1-z_c^2/(1+p)^2\right]^{-1}$, where $t_{\rm s}/t_{\rm c}\approx0.1$ is the per-sample cost ratio. Averaged over impact parameters, the measured full-transit speed-up over the vectorised closed form is 5.9 for $p=0.0092$ and 1.6 for $p=0.1$ (Table~\ref{tab:timing}).

The per-curve set-up overhead for the interior series is negligible: assembling the coefficients $a_j(p)$ requires $(M+1)^2=144$ multiply--add operations, while locating the cut-off $z_c$ requires a monotone root search on $B_M$. Each evaluation of $B_M$ costs $O(M)$ operations, and a regula falsi search on $\ln B_M$ converges in roughly ten evaluations ($\approx 3\,\mu$s in total).

\subsection{Parameter inference} \label{sec:inference}

In practical transit analysis, a faster or more accurate forward model is valuable insofar as it accelerates posterior sampling without introducing bias into the inferred parameters. To verify this end to end, we fitted synthetic transit light curves using the affine-invariant ensemble Markov chain Monte Carlo (MCMC) sampler \texttt{emcee} \citep{ForemanMackey2013emcee}, performing each fit once with \texttt{batman} and once with \texttt{pizzetti} at their respective default settings. Synthetic photometry was generated using our exact Green's-theorem quadrature (with both the interior series and specialised limb methods disabled) and corrupted with Gaussian white noise. We examined two representative planetary geometries. The first corresponds to a TESS-like hot Jupiter observed at 2-min cadence across seven transits ($P_{\rm orb}=3.5$\,d, $p=0.1$, $a/R_\star=9$, $b=0.35$, photometric noise 500\,ppm, and 1316 total samples, of which 658 lie in transit); the second corresponds to a Kepler-like super-Earth observed at 1-min cadence across 30 transits ($P_{\rm orb}=10$\,d, $p=0.02$, $a/R_\star=20$, $b=0.2$, photometric noise 150\,ppm, and 10\,380 total samples, of which 6870 lie in transit). Both systems were modelled under the power-2 law with injected parameters $(c,\alpha)=(0.6,0.6)$, once holding the exponent $\alpha$ fixed at its true value and once treating $\alpha$ as a free parameter. Comparing these four runs disentangles the dependence on radius ratio---since a hot Jupiter spends a substantially larger fraction of its transit in ingress and egress---from the per-call overhead of recomputing the series tables and limb weights whenever $\alpha$ varies. A fifth run fitted the hot Jupiter under the standard quadratic law with $(u_1,u_2)=(0.40,0.25)$, the most common configuration in practice, for which limb samples are evaluated in closed form. In each run, we sampled the mid-transit epoch $t_0$, orbital period $P_{\rm orb}$, radius ratio $p$, scaled semi-major axis $a/R_\star$, impact parameter $b$, and the limb-darkening parameters (using the triangular parameterization $q_1,q_2$ of \citealt{Kipping2013} for the quadratic law, and $c$ or $(c,\alpha)$ for the power-2 law) under uniform priors. All \texttt{emcee} runs employed 32 walkers for 20\,000 steps (discarding the initial 4000 steps as burn-in) and shared identical initial walker positions and pseudorandom number streams, ensuring that paired chains differed solely through the underlying transit-flux evaluation.

\begin{figure*}[t]
\centering
\includegraphics[width=0.49\textwidth]{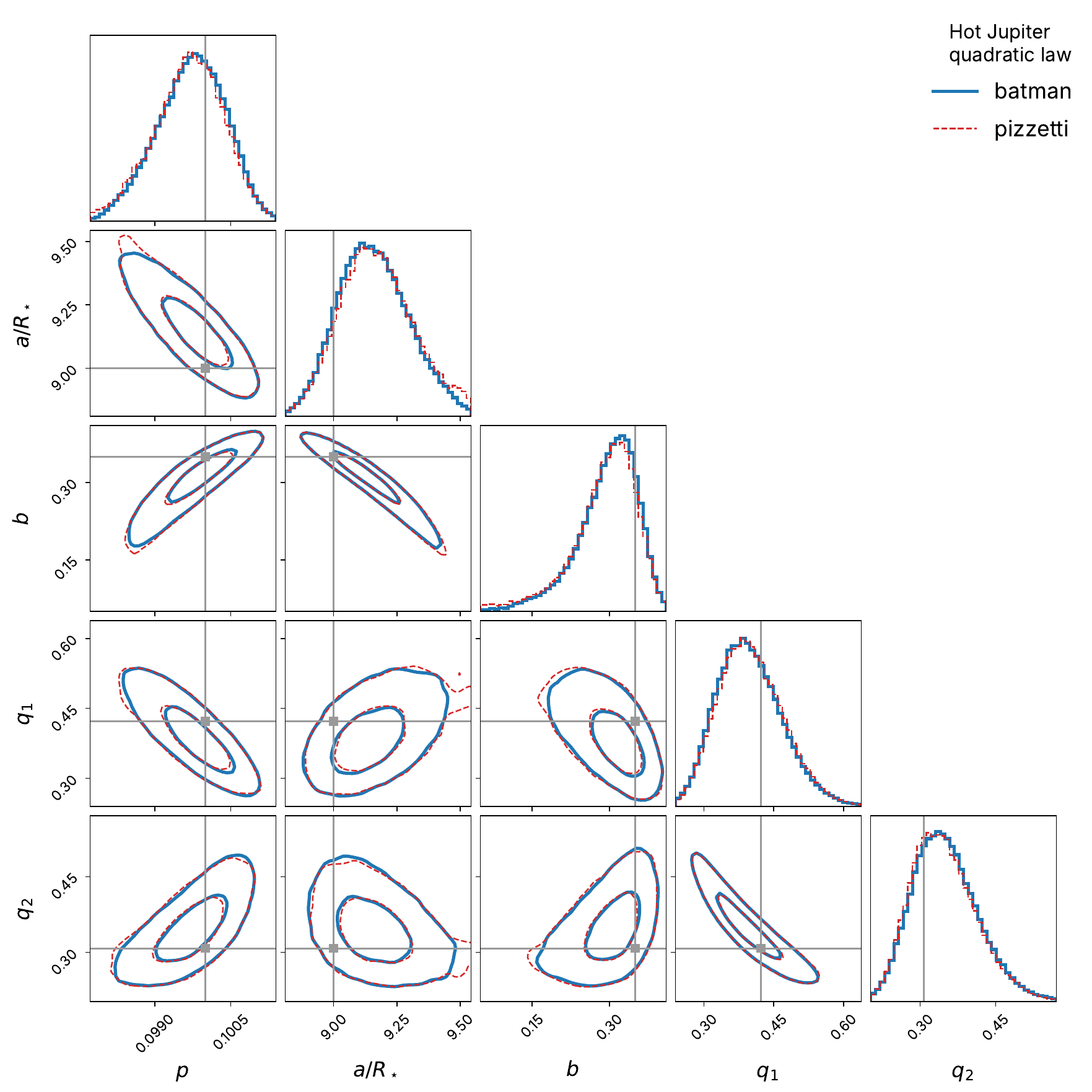}\hfill
\includegraphics[width=0.49\textwidth]{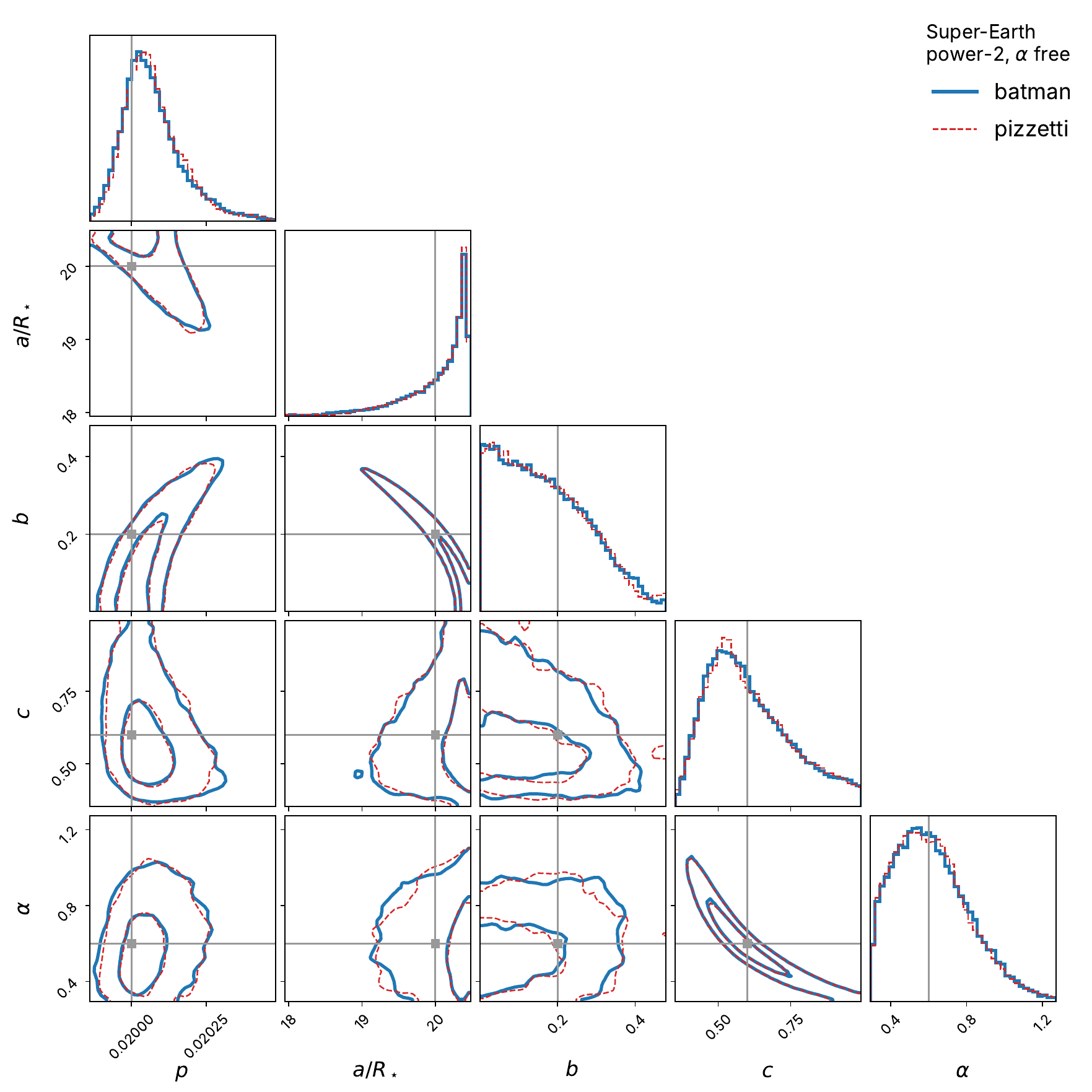}
\caption{Marginal posterior distributions for two of the synthetic transit fits summarised in Table~\ref{tab:inference}, obtained with \texttt{emcee} using \texttt{batman} (blue solid contours) and \texttt{pizzetti} (red dashed contours) under identical likelihood functions, initial walker positions, and pseudorandom number streams (Sect.~\ref{sec:inference}). \emph{Left:} hot Jupiter at TESS-like 2-min cadence with quadratic limb darkening parameterised by $q_1,q_2$ \citep{Kipping2013}. \emph{Right:} super-Earth at Kepler-like 1-min cadence with power-2 limb darkening and a free exponent $\alpha$. Shown are the radius ratio $p$, scaled semi-major axis $a/R_\star$, impact parameter $b$, and the limb-darkening parameters; the omitted parameters $t_0$ and $P_{\rm orb}$ exhibit equally close agreement. Contours enclose 39\,\% and 86\,\% of the posterior mass, and grey lines mark the injected ground-truth values. The slight residual differences between the contours, primarily in the tails of the super-Earth distribution, reflect finite-sample Monte Carlo variance between the two chains rather than systematic differences between the forward models.}
\label{fig:inference}
\end{figure*}

The resulting posterior distributions are statistically indistinguishable (Fig.~\ref{fig:inference}, Table~\ref{tab:inference}). Measured in units of the marginal posterior standard deviation $\sigma_{\rm post}$, the posterior medians obtained with the two codes agree to within $0.02$--$0.08\,\sigma_{\rm post}$ across all parameters and all five fits---corresponding to at most 2.2 times the Monte Carlo standard error of the difference (given effective sample sizes of 450--2400 per parameter)---while the widths of the 68\,\% credible intervals agree to within 1--6\,\%. Evaluated across the posterior samples, \texttt{pizzetti} deviates from the exact quadrature reference by at most $7\times10^{-10}$ in every fit, whereas \texttt{batman} deviates by up to $9\times10^{-9}$ for the quadratic law and $1$--$2\times10^{-6}$ for the power-2 law (1.3\,\% of the per-point photometric noise in the super-Earth dataset). Because paired runs share the exact same random proposal stream, their MCMC trajectories remain bit-for-bit identical until a tiny likelihood discrepancy flips a Metropolis--Hastings acceptance decision---which occurs after 846 steps in the quadratic-law chain and after 6--34 steps in the power-2 chains. At these noise levels and observational baselines, the numerical residuals of \texttt{batman} do not yet bias the inferred posteriors; however, as discussed in Sect.~\ref{sec:intro}, coherent model errors become increasingly prominent relative to statistical uncertainties when stacking longer baselines or higher-precision photometry.

\begin{table*}
\centering
\caption{Bayesian parameter inference with \texttt{emcee} (Sect.~\ref{sec:inference}): wall-clock time budget and posterior agreement between \texttt{batman} and \texttt{pizzetti} across five synthetic fits, each using 32 walkers and 20\,000 steps ($6.4\times10^5$ likelihood evaluations) on a single Intel Xeon thread (Python~3.13, \texttt{numba}~0.68, \texttt{batman}~2.5.3). $N_{\rm par}$: number of fitted parameters. Total: wall-clock runtime of the complete \texttt{emcee} run; l.c.\ (light curve): time spent inside the light-curve evaluation routine (Keplerian orbit and transit flux); overh.\ (overhead): all remaining operations (\texttt{emcee} proposals and bookkeeping, parameter assignment, and $\chi^2$ summation), measured by subtraction. Speed-up: ratio of \texttt{batman} to \texttt{pizzetti} execution times. $\Delta$med$/\sigma_{\rm post}$: maximum difference between posterior medians across all fitted parameters, in units of the marginal posterior standard deviation $\sigma_{\rm post}$. $\Delta$width: maximum relative difference in the widths of the 68\,\% credible intervals. Model error: maximum absolute flux residual relative to the exact quadrature reference across the posterior samples.}
\label{tab:inference}
\footnotesize\setlength{\tabcolsep}{2.6pt}
\begin{tabular}{lcrrrrrrcccccc}
\hline\hline
 & & \multicolumn{3}{c}{\texttt{batman} (s)} & \multicolumn{3}{c}{\texttt{pizzetti} (s)} & \multicolumn{2}{c}{speed-up} & & & \multicolumn{2}{c}{model error} \\
Fit & $N_{\rm par}$ & total & l.c. & overh. & total & l.c. & overh. & total & l.c. & $\Delta$med$/\sigma_{\rm post}$ & $\Delta$width & \texttt{batman} & \texttt{pizzetti} \\
\hline
\input{tables/inference_grid.tex} 
\hline
\end{tabular}
\end{table*}

Table~\ref{tab:inference} partitions the wall-clock runtime of each fit into the time spent inside the light-curve evaluation routine---computing the Keplerian orbit and transit flux, which both codes perform within the same call---and the external overhead, comprising \texttt{emcee}'s proposal generation and bookkeeping, Python parameter assignment, and the $\chi^2$ summation. This overhead amounts to 7--16\,s per run (11--25\,$\mu$s per likelihood evaluation) and is identical between the two codes to within a few seconds; while negligible for \texttt{batman}, it accounts for 14--43\,\% of the total runtime for \texttt{pizzetti}. Considering light-curve evaluation alone, \texttt{pizzetti} runs 3.7--7.1 times faster than \texttt{batman}, reducing total wall-clock runtimes by a factor of 3.3--6.0. Three trends stand out. First, the speed-up is largest for the hot Jupiter with a fixed exponent (a factor of 7.1 in the light-curve call): \texttt{batman}'s adaptive annular quadrature expends most of its effort on the numerous in-transit points of a deep transit, whereas \texttt{pizzetti} evaluates the limb samples of the hot Jupiter ($\approx30$\,\% of the in-transit points for $p=0.1$ and $b=0.35$, compared to $\approx5$\,\% for the super-Earth) via the Chebyshev interpolants of Sect.~\ref{sec:trap} in a few tens of nanoseconds per sample. Second, allowing $\alpha$ to vary freely adds 45--50\,$\mu$s per call in \texttt{pizzetti} (increasing the per-call light-curve time from 0.067 to 0.112\,ms for the hot Jupiter, and from 0.123 to 0.174\,ms for the super-Earth), because each proposed exponent requires rebuilding the series tables, trapezoid weights, and Chebyshev interpolants, whereas \texttt{batman}'s quadrature cost is insensitive to whether $\alpha$ varies. Consequently, the light-curve speed-up decreases from 7.1 to 4.3 for the hot Jupiter and from 5.2 to 3.7 for the super-Earth. Third, under the quadratic law, where limb samples use the closed-form elliptic-integral solution and no set-up depends on the limb-darkening coefficients, the light-curve evaluation requires just 14\,$\mu$s per call---5.2 times faster than \texttt{batman}---leaving the external sampler overhead as the dominant component of \texttt{pizzetti}'s runtime. If \texttt{batman}'s numerical integration tolerance is tightened to approach \texttt{pizzetti}'s precision (\texttt{max\_err} $=0.01$\,ppm), its power-2 likelihood evaluation for the super-Earth slows from 0.6 to 3.6\,ms (19 times slower than \texttt{pizzetti}) while still leaving systematic residuals of $4\times10^{-8}$. Our native Julia implementation, \texttt{Pizzetti.jl} (Sect.~\ref{sec:software}), which employs the same limb algorithms, evaluates the quadratic-law hot-Jupiter and free-$\alpha$ super-Earth likelihoods in 0.026\,ms and 0.22\,ms, respectively; computing the exact log-likelihood gradient with respect to all seven parameters requires 0.24\,ms and 3.2\,ms---roughly 9 to 15 times the cost of a single forward evaluation---by coupling forward-mode automatic differentiation with the exact analytical flux derivatives of Sect.~\ref{sec:derivs}. All reproduction scripts are provided in the public repository (\texttt{examples/inference}).

The overall speed-up in an MCMC fit is naturally smaller than the twelve-fold acceleration of the isolated interior series (Table~\ref{tab:timing}), both because every likelihood evaluation must also solve Kepler's equation and accumulate $\chi^2$ across all in- and out-of-transit samples, and because limb evaluations cost roughly an order of magnitude more than interior ones. The least favourable geometry is a grazing transit, which lacks an interior phase altogether. Repeating our per-call benchmark with identical parameters except for $b=1-p$ (where the interior phase just vanishes) or $b=1$, \texttt{pizzetti} remains 3.3--3.4 times faster than \texttt{batman} for the quadratic-law hot Jupiter---where the acceleration derives entirely from the vectorised elliptic-integral evaluation---and 3.0 and 2.3 times faster, respectively, for the free-$\alpha$ super-Earth, whose power-2 limb samples are evaluated via the Chebyshev interpolants of Sect.~\ref{sec:trap} (or 1.8 and 1.5 times faster when using the contact expansions). Even in grazing geometries where the interior series is never invoked, \texttt{pizzetti} thus retains a 2--3.5-fold advantage over \texttt{batman}, set by the efficiency of its limb algorithms and the shared orbital and likelihood overheads. Conversely, the relative speed-up grows as the number of flux evaluations per likelihood call increases: with ten times as many transits (70 for the hot Jupiter and 300 for the super-Earth), the per-call speed-up rises from 4.4 to 6.5 for the quadratic-law hot Jupiter and from 3.4 to 5.1 for the free-$\alpha$ super-Earth; supersampling each 2-min or 1-min exposure by a factor of 15, as required for long-cadence photometry, raises these factors further to 7.6 and 6.1, respectively.

\section{Discussion} \label{sec:discussion}

Fast, high-precision calculations of limb-darkened transit light curves underpin a wide variety of exoplanetary applications, including large-scale transit searches for exoplanets and exomoons \citep{Carter2013, Kruse2019, Hippke:2019tq,HippkeHeller2022}, transmission spectroscopy across many wavelength channels \citep{Brown2001}, and photodynamical modelling of multi-body systems \citep[e.g.,][]{Almenara2018}. Transit search pipelines evaluate millions of trial light curves across dense grids of orbital period, epoch, duration, and impact parameter to maximise detection sensitivity for periodic and quasi-periodic signals. Similarly, spectroscopic and photodynamical analyses repeatedly evaluate light-curve models across thousands to millions of steps during non-linear optimisation, MCMC, or nested sampling. Across all of these domains, accelerating the forward model directly reduces wall-clock inference time, provided that numerical accuracy is not compromised. The series expansions developed in this work deliver this speed-up while guaranteeing high numerical fidelity, as demonstrated for Bayesian parameter inference in Sect.~\ref{sec:inference}. Because our derivations apply to any intensity profile expressible as a linear combination of powers of the stellar elevation $\mu=\sqrt{1-r^2}$ --- a class that encompasses virtually all standard parameterised limb-darkening laws --- we now discuss the broader generality, edge-case behaviour, and software architecture of our method.

\paragraph{Other intensity laws.}
Any limb-darkening profile of the form in Eq.~(\ref{eq:law}) can be evaluated term by term within our framework: components with even integer $\alpha_i$ reduce to exact polynomials, while each non-even exponent $\alpha_i>0$ is handled by the interior series for $z\le z_c$ and by either the fixed-node Bartky rule or the contact expansions for $z>z_c$. With our default truncation order $M=11$, the condition $M+1>\alpha/2$ of Theorem~\ref{thm:bound} guarantees the closed-form interior error bound for all $\alpha<2(M+1)=24$, well beyond the exponents of physical stellar-atmosphere laws; the contact expansions of Sect.~\ref{sec:contact} likewise apply to any $\alpha>0$ (validated numerically across $0\le\alpha\le\tfrac52$, with certified pieces verified across $0.6\le\alpha\le1.7$). For all such profiles, the closed-form error bound in Eq.~(\ref{eq:fluxbound_gen}) replaces the empirical accuracy checks required by earlier low-order approximations (Sect.~\ref{sec:intro}). While \citet{2026MNRAS.549ag830C} recently proposed closed-form hypergeometric expressions for arbitrary real-power laws, we caution that several of their formulae contain analytical errors.\footnote{Specifically, their closed-form expression for Region~2 (their Theorem~3.7) is incorrect whenever $p>z$.}

Recent stellar-atmosphere studies have shown that power-2 and four-parameter non-linear profiles reproduce the limb darkening of three-dimensional radiation-hydrodynamic and spherical-atmosphere models significantly more faithfully than linear or quadratic laws \citep{Sing2009,Keers2024,Coulombe2024,Kostogryz2024}. Fast, machine-precision algorithms for these flexible laws thus remove a key computational bottleneck in high-precision transit modelling.

\paragraph{Comparison with \texttt{batman}.}
We carried out an extensive cross-validation against \texttt{batman} across the uniform, linear, quadratic, square-root, four-parameter, and power-2 ($\alpha=0.6$ and $\alpha=1$) limb-darkening laws, spanning radius ratios $p\in\{0.0092, 0.05, 0.1, 0.2, 0.3\}$ and impact parameters $b\in\{0, 0.5, 0.85, 1\}$ with 4000 samples per light curve. Even at its finest step-size setting ($\mathrm{fac}=10^{-5}$), \texttt{batman}'s numerical integrator converges in the interior phase but exhibits persistent systematic errors during ingress and egress that are independent of step size and scale roughly linearly with $p$: from $3\times10^{-9}$ at $p=0.0092$ up to $8.5\times10^{-8}$ at $p=0.2$. At the points of maximum discrepancy in every test curve, our 40-digit \texttt{mpmath} reference confirmed \texttt{pizzetti}, whose errors there remained below $7\times10^{-12}$ (when run with an interior tolerance of $\tau=10^{-10}$). Inspection of \texttt{batman}'s source code reveals that these ingress/egress residuals stem from a hard-coded radial clamp in its stellar intensity routines, which replaces normalised radii $r > 0.99995$ with $0.99995$ and thereby overestimates the surface brightness across the outermost $5\times10^{-5}$ of the stellar radius. Meanwhile, \texttt{batman}'s analytic quadratic-law routine approximates the complete elliptic integrals using piecewise polynomials that incur errors of up to $1.7\times10^{-8}$. When we modified \texttt{batman} to remove the radial clamp and evaluated the quadratic law via its adaptive numerical integrator at $\mathrm{fac}=10^{-5}$, \texttt{pizzetti} and \texttt{batman} agreed to within $3\times10^{-12}$ throughout ingress and egress and to within $9\times10^{-11}$ globally across all laws and geometries (at $\tau=10^{-10}$, or $8.6\times10^{-10}$ at the default $\tau=10^{-9}$).

\paragraph{Behaviour near second contact.}
The interior error bound $B_M$ diverges as $\varepsilon_{\max}\to1$ ($z\to1-p$) because the disk mean $D_\alpha(z,p)$ ceases to be analytic at internal tangency. As shown in Sect.~\ref{sec:secondcontact}, the flux just inside second contact contains a non-analytic term scaling as $(1-p-z)^{(\alpha+3)/2}$, or as $(1-p-z)^{(\alpha+3)/2}\ln(1-p-z)$ when $\alpha$ is an odd integer. For quadratic limb darkening ($\alpha=1$), this leading singular term is proportional to $(1-p-z)^2\ln(1-p-z)$, which in the elliptic-integral formulation originates from the logarithmic singularity of the complete elliptic integral of the first kind as its modulus approaches unity. Because of this branch-point singularity, no finite polynomial truncation of the interior series can maintain a fixed error tolerance all the way to $z=1-p$, and the normalised reach $z_c/(1-p)$ gradually contracts as $p$ increases (Table~\ref{tab:zcut}). The limb methods of Sect.~\ref{sec:contact} resolve this difficulty and take over seamlessly for $z>z_c$: the fixed-node rule converges uniformly up to the contact, while its Chebyshev interpolants and the contact expansions factor out the singular $(1-p-z)^{(\alpha+3)/2}$ and logarithmic terms explicitly. For small transiting bodies such as Earth-sized planets and exomoons, the transition zone between $z_c$ and $1+p$ accounts for only a few per cent of the total in-transit duration (Table~\ref{tab:coverage}).

\paragraph{Implementation.}
Because the interior polynomial in Eq.~(\ref{eq:final}) contains no branches, singular divisions, or iterative loops --- and depends on the separation $z$ solely through $z^2$ --- a SIMD-vectorised implementation can evaluate it across all time samples simultaneously and identify interior points via the simple comparison $z^2\le z_c^2$, so that interior samples never need the square root that forms $z$ from the sky-plane coordinates. For samples with $z>z_c$, the implementation follows the decision structure of Fig.~\ref{fig:flow} and Sect.~\ref{sec:strategy}. The degree-32 fixed-order contact expansions can be selected explicitly; the certified piecewise polynomials of Sect.~\ref{sec:contactexp} can be enabled via a flag, adding 5--64\,ms per light curve and returning a boolean mask indicating which samples are mathematically certified. Because the Julia implementation \texttt{Pizzetti.jl} (Sect.~\ref{sec:software}) is written generically over abstract number types, it composes seamlessly with the Julia ecosystem: paired with forward-mode automatic differentiation (\texttt{ForwardDiff.jl}), it dispatches to the exact analytical derivatives of Sect.~\ref{sec:derivs} at every sample --- including directly on the contact points, where automatic differentiation through elliptic-integral iterations or numerical quadrature rules suffers from severe accuracy loss; evaluated in arbitrary precision (\texttt{BigFloat}), it generates transit light curves to any desired working precision; and evaluated with interval arithmetic (\texttt{IntervalArithmetic.jl}), it returns mathematically rigorous enclosures of the interior flux that bound both truncation and floating-point rounding errors. Finally, \texttt{Pizzetti.jl} exposes a drop-in interface compatible with \texttt{Limbdark.jl} \citep{Agol2020}, supplying closed-form gradients for the quadratic law and composing directly with \texttt{NbodyGradient.jl} to compute photodynamical transit light curves differentiated with respect to initial orbital elements.

\section{Conclusions} \label{sec:conclusions}

Whenever an occulting body lies completely within the stellar disk, the limb-darkened transit flux for any intensity profile built from powers of $\mu$ can be expressed as an elementary, absolutely convergent infinite series. When regrouped in powers of the radius ratio $p$, this expansion coincides with the two-dimensional disk mean-value series of \citet{Pizzetti1909}, whose leading one- and two-term truncations recover the centre-intensity small-planet approximation and the \texttt{qpower2} algorithm, respectively. When truncated at binomial order $M$, the interior series simplifies to a fractional power of $1-z^2$ multiplied by a degree-$M$ polynomial in $1/(1-z^2)$ whose coefficients depend solely on $p$. Because all terms beyond $m>\alpha/2$ share a uniform sign, the truncation remainder admits a simple closed-form upper bound, enabling a single separation cut-off $z_c$ per light curve to guarantee any user-prescribed error tolerance. At order $M=11$ and a tolerance of $10^{-8}$, the interior polynomial covers 96--98\,\% of the in-transit duration for an Earth-sized planet and 60--77\,\% for a Jupiter-sized planet transiting a Sun-like star, executing roughly twelve times faster per sample than a SIMD-vectorised elliptic-integral evaluation. To treat the remaining phases near and across the stellar limb, our default method writes the limb integral as a complete integral that a fixed-node trapezoid rule, in a variable related to Bartky's transformation, evaluates to $10^{-15}$ without any set-up; the singular part at second contact is the same integral at the complementary modulus, and Chebyshev interpolants built from it bring the cost down to a few tens of nanoseconds per sample at a set-up cost of tens of microseconds per light curve. Where a proven error bound is required, we expanded the hypergeometric flux representation about first and second contact, isolating the non-analytic singular terms at second contact explicitly. The coefficients of these contact expansions likewise depend only on $p$. At fixed order, the contact expansions reproduce the transit flux of any power-law limb-darkening profile to $10^{-15}$ without elliptic integrals or numerical quadrature, running 15 to 22 times faster per sample than quadrature; when partitioned into low-degree pieces, they also carry a proven truncation-error bound. In end-to-end MCMC fits, \texttt{pizzetti} recovers posterior distributions identical to those of \texttt{batman} while reducing the time spent in the light-curve model by a factor of 3.7 to 7.1 and the wall-clock time of the complete fit by a factor of 3.3 to 6.0; for grazing transits without an interior phase, the gain is a factor of 2--3.5.

Our approach nevertheless has several limitations that suggest natural directions for future work. First, the interior reach $z_c/(1-p)$ contracts as $p$ increases, so that light curves of large planets, and grazing transits of any planet, rely on the limb algorithms over an increasing fraction of the transit; these cost 30--300\,ns per sample, against $\approx1$\,ns for the interior series. The fixed-node rule and its interpolants reduce the set-up that must be repeated whenever a non-linear limb-darkening exponent (such as $\alpha$ in the power-2 law) varies during a fit from 0.1--1.7\,ms to tens of microseconds, but they are verified numerically rather than proven, and they are limited to $p<0.3$, beyond which a pole of the integrand approaches the real axis near second contact. Second, the certified error bound for the contact pieces is currently restricted to $p\le0.2$ (or $p\le0.15$ at $\tau=10^{-12}$) because the auxiliary series in $j$ converges slowly as the occulter rim approaches the stellar centre ($z\to p$), requiring larger occulters to fall back to numerical quadrature; moreover, certifying the piecewise bound adds 5--64\,ms of set-up time per light curve. Third, our analytical bounds are derived in exact real arithmetic; floating-point round-off is controlled empirically in standard double precision, though it can be bounded strictly using the interval-arithmetic mode of \texttt{Pizzetti.jl}. Fourth, Theorem~\ref{thm:bound} bounds the error of the truncated series itself rather than that of its term-by-term derivative, so exact hypergeometric expressions (Sect.~\ref{sec:derivs}) are used for the derivatives with respect to $z$ and $p$, whereas the derivative with respect to a free limb-darkening exponent, which has no such closed form, is computed from the series and from finite differences. Finally, our derivation relies on expanding the stellar intensity in powers of $\mu$; extending these elementary series techniques to logarithmic or exponential limb-darkening profiles, gravity-darkened or rotationally oblate stars, and non-circular or overlapping occulters (such as oblate planets, planetary rings, or mutual planet--moon transits) remains an interesting subject for future investigation.

\begin{acknowledgements}
AI was used to derive the solution (Anthropic Claude Opus 5.5, Fable 5.1; OpenAI Astra 6.0) and to draft much of the text (Google Gemini Argon 4.0). The software used in this work is listed in Sect.~\ref{sec:discussion}: \texttt{numba}, \texttt{NumPy}, \texttt{mpmath}, \texttt{batman} \citep{Kreidberg2015batman}, \texttt{emcee} \citep{ForemanMackey2013emcee}, \texttt{Julia}, \texttt{ForwardDiff.jl}, \texttt{IntervalArithmetic.jl}, \texttt{Limbdark.jl} \citep{Agol2020}, and \texttt{NbodyGradient.jl}. R.~Heller acknowledges support from the German Aerospace Agency (Deutsches Zentrum f{\"u}r Luft- und Raumfahrt) under PLATO Data Center grants 50OO1501 and 50OP1902.
\end{acknowledgements}

\bibliographystyle{aa}
\bibliography{paper}

\begin{appendix}

\section{Notation} \label{app:notation}

Table~\ref{tab:notation} lists the principal symbols of this paper with the section or equation where each is introduced. Symbols used only within a single equation or paragraph are defined there and are omitted from the table.

\begin{table*}
\centering
\caption{Principal notation.}
\label{tab:notation}
\footnotesize
\begin{tabular}{lp{0.62\textwidth}l}
\hline\hline
Symbol & Meaning & Defined in \\
\hline
\multicolumn{3}{l}{\emph{Geometry and limb darkening}} \\[2pt]
$p,\ z,\ b$ & radius ratio; projected centre-to-centre separation (in stellar radii); impact parameter & Sect.~\ref{sec:geometry} \\
$r,\ \mu$ & radial distance from the stellar centre; stellar elevation $\mu=\sqrt{1-r^2}$ & Sect.~\ref{sec:geometry} \\
$\rho,\ \phi$ & polar coordinates centred on the occulter & Fig.~\ref{fig:geometry} \\
$I(\mu),\ c_i,\ \alpha_i$ & specific intensity $\sum_ic_i\mu^{\alpha_i}$; its coefficients and exponents & Eq.~(\ref{eq:law}) \\
$u_1,\ u_2$;\ $c,\ \alpha$ & coefficients of the quadratic law; parameters of the power-2 law $1-c(1-\mu^\alpha)$ & Table~\ref{tab:laws} \\
$F,\ F_\star$ & normalised transit flux; unocculted stellar flux & Eq.~(\ref{eq:fluxP}) \\
$P_\alpha$ & integral of $\mu^\alpha$ over the occulted part of the stellar disk & Eq.~(\ref{eq:Pdef}) \\
$\avg{f},\ D_\alpha$ & area mean over the occulting disk; $D_\alpha=\avg{\mu^\alpha}$ & Eq.~(\ref{eq:D}) \\
\multicolumn{3}{l}{\emph{Interior series}} \\[2pt]
$w,\ v$ & $w=1-z^2$, $v=1/w$ & Eqs.~(\ref{eq:eps}), (\ref{eq:moments}) \\
$\varepsilon,\ \varepsilon_{\max}$ & relative deviation of $1-r^2$ from $w$; its maximum on the occulting disk & Eqs.~(\ref{eq:eps}), (\ref{eq:e}) \\
$\beta_m(\alpha)$ & signed binomial coefficients & Eq.~(\ref{eq:beta}) \\
$M,\ S_M$ & truncation order; partial sum of the interior series & Eq.~(\ref{eq:SM}) \\
$a_j(p),\ A_{jq}$ & polynomial coefficients in $v$; their numerical constants & Eqs.~(\ref{eq:poly}), (\ref{eq:A}) \\
$B_M$ & closed-form upper bound on the truncation error of $S_M$ & Eq.~(\ref{eq:bound}) \\
$\tau,\ z_c$ & flux tolerance; separation cut-off of the interior series & Cor.~\ref{cor:cut} \\
$T_n$ & term of order $p^{2n}$ in the mean-value expansion & Eq.~(\ref{eq:Tn}) \\
\multicolumn{3}{l}{\emph{Limb}} \\[2pt]
$s,\ s_\pm$ & $s=r^2$; $s_\pm=(z\pm p)^2$ & Eq.~(\ref{eq:P1d}) \\
$x,\ k,\ \kappa$ & $x=1-(z-p)^2$, $k=x/(4zp)$, $\kappa=1/k$ & Eq.~(\ref{eq:vars}) \\
$y,\ y'$ & $1-k$ and $1-\kappa$: distances from second contact outside and inside the disk & Eq.~(\ref{eq:vars}) \\
$\zeta_j$ & coefficients of the single-index hypergeometric expansions & Eq.~(\ref{eq:ingress}) \\
$\nu$ & parameter excess of a Gauss function at unit argument & Eq.~(\ref{eq:conn}) \\
$\vartheta,\ \beta$ & rim angle with $1-s=x\cos^2\vartheta$; variable $\tan\vartheta=\sinh\beta$ & Eq.~(\ref{eq:J}) \\
$\mathcal K,\ \mathcal K_{\rm reg},\ \mathcal K_{\rm sing}$ & complete limb integral; its regular and singular parts at second contact & Eqs.~(\ref{eq:J}), (\ref{eq:Kdec}) \\
$h,\ \gamma$ & trapezoid step; shift of the integration contour inside the disk & Sect.~\ref{sec:trap} \\
\multicolumn{3}{l}{\emph{Inference}} \\[2pt]
$t_0,\ P_{\rm orb},\ a/R_\star$ & mid-transit time, orbital period, scaled semi-major axis & Sect.~\ref{sec:inference} \\
$\sigma_{\rm post}$ & marginal posterior standard deviation & Sect.~\ref{sec:inference} \\
\hline
\end{tabular}
\end{table*}

\section{Proof of the truncation-error bound} \label{app:proofbound}

Here we present the proof of Theorem~\ref{thm:bound}.

\begin{proof}
By Theorem~\ref{thm:series}, the truncation remainder is $D_\alpha-S_M=w^{\alpha/2}\sum_{m>M}\beta_m\avg{\varepsilon^m}$. For all $m\ge M+1>\alpha/2$, the binomial coefficients $\beta_m$ share the uniform sign $(-1)^{\lceil\alpha/2\rceil}$ (Eq.~\ref{eq:ratio}), while every disk moment satisfies $\avg{\varepsilon^m}\ge0$ (Lemma~\ref{lem:moments}). Consequently, the remainder $D_\alpha-S_M$ has the sign $(-1)^{\lceil\alpha/2\rceil}$ and its magnitude equals $w^{\alpha/2}\sum_{m>M}|\beta_m|\avg{\varepsilon^m}$. Because $|\beta_m|$ is non-increasing for $m>\alpha/2$, we have $|\beta_m|\le|\beta_{M+1}|$ for all $m>M$. Furthermore, since $|\varepsilon|\le \varepsilon_{\max}$ everywhere on the occulting disk and $M+1$ is even,
\begin{equation}
\avg{\varepsilon^m}\le\avg{|\varepsilon|^{m}}\le \varepsilon_{\max}^{\,m-M-1}\avg{|\varepsilon|^{M+1}}=\varepsilon_{\max}^{\,m-M-1}\avg{\varepsilon^{M+1}} .
\end{equation}
Factoring out $|\beta_{M+1}|\avg{\varepsilon^{M+1}}$ and summing the geometric series $\sum_{m>M}\varepsilon_{\max}^{\,m-M-1}=(1-\varepsilon_{\max})^{-1}$ yields Eq.~(\ref{eq:bound}). To establish monotonicity in $z$, we substitute Eq.~(\ref{eq:moments}) into Eq.~(\ref{eq:bound}) to write
\[
B_M=|\beta_{M+1}|\,w^{\alpha/2-M-1}\sum_l G_{M+1,l}\,z^lp^{2M+2-l}\,(1-\varepsilon_{\max})^{-1}.
\]
On $z\in[0,1-p)$, the prefactor $w^{\alpha/2-M-1}=(1-z^2)^{\alpha/2-M-1}$ is strictly increasing with $z$ because $\alpha/2-M-1<0$ and $w$ decreases with $z$; each term $G_{M+1,l}\,z^lp^{2M+2-l}$ has positive coefficients and is non-decreasing with $z$; and $(1-\varepsilon_{\max})^{-1}$ is strictly increasing because $\varepsilon_{\max}$ increases with $z$.
\end{proof}

\section{Tables} \label{app:tables}

Tables~\ref{tab:bound}--\ref{tab:timing} present the detailed numerical benchmarks discussed in Sect.~\ref{sec:numerics}.

\begin{table}
\centering
\caption{Comparison of the true truncation error of the interior series $S_{11}$ against the theoretical upper bound $B_{11}$ (Theorem~\ref{thm:bound}) for $\alpha=1$, expressed in units of $p^2D_1$ (multiply by $\Omega|u_1+2u_2|$ to obtain the corresponding quadratic-law flux error). Here $D_1=\avg{\mu}$ is the exact disk mean of Eq.~(\ref{eq:D}), computed by arbitrary-precision quadrature, and ``ratio'' is $B_{11}/(S_{11}-D_1)$. All errors are positive.}
\label{tab:bound}
\begin{tabular}{rrccc}
\hline\hline
$p$ & $z/(1-p)$ & $p^2(S_{11}-D_1)$ & $p^2B_{11}$ & ratio\\
\hline
\input{tables/error_bound_binomial.tex} 
\hline
\end{tabular}
\end{table}

\begin{table}
\centering
\caption{Accuracy of the binomial truncation $S_{11}$ and tightness of the bound $B_{11}$ for exponents $\alpha$ other than the quadratic-law value $\alpha=1$ (errors in units of $D_\alpha$). The case $\alpha=0.6$ corresponds to a power-2 law, while $\alpha=\tfrac12$ and $\tfrac32$ appear in Claret's four-parameter law.}
\label{tab:powers}
\begin{tabular}{rrrccc}
\hline\hline
$\alpha$ & $p$ & $z/(1-p)$ & $|S_{11}-D_\alpha|$ & $B_{11}$ & ratio \\
\hline
\input{tables/powers.tex} 
\hline
\end{tabular}
\end{table}

\begin{table*}
\centering
\caption{Normalised separation cut-off $z_c/(1-p)$ below which $p^2B_M\le\tau$ for all $z\le z_c$ ($\alpha=1$).}
\label{tab:zcut}
\begin{tabular}{rrccccccc}
\hline\hline
$\tau$ & $M$ & $p=0.005$ & 0.0092 & 0.02 & 0.05 & 0.1 & 0.15 & 0.2 \\
\hline
\input{tables/zcut.tex} 
\hline
\end{tabular}
\end{table*}

\begin{table}
\centering
\caption{Fraction of the total in-transit duration spent entirely inside the stellar disk (``interior'', $z\le 1-p$) and covered by the interior series $S_{11}$ at tolerance $p^2B_{11}\le10^{-8}$ (``series'', $z\le z_c$), both for a central transit ($b=0$) and averaged over impact parameters uniform in $b\in[0,1+p)$.}
\label{tab:coverage}
\begin{tabular}{rccccc}
\hline\hline
 & & \multicolumn{2}{c}{$b=0$} & \multicolumn{2}{c}{$b$ averaged} \\
$p$ & $z_c/(1-p)$ & interior & series & interior & series \\
\hline
\input{tables/coverage.tex} 
\hline
\end{tabular}
\end{table}

\begin{table*}
\centering
\caption{Accuracy and cost of the fixed-node limb rule and its Chebyshev interpolants (Sect.~\ref{sec:trap}) across $z_c<z<1+p$ ($\tau=10^{-9}$): maximum absolute flux error against a 40-digit reference at 44 separations (including points within $10^{-13}p$ of the contacts), interpolant set-up time per light curve (all exponents of the law), and evaluation time per limb sample; the last column repeats the Green's-theorem quadrature on the same machine. Single thread of an Intel Xeon with \texttt{numba}~0.68.}
\label{tab:trap}
\footnotesize\setlength{\tabcolsep}{4pt}
\begin{tabular}{lrcrcrrr}
\hline\hline
 & & \multicolumn{2}{c}{direct rule} & \multicolumn{3}{c}{interpolants} & quadr. \\
Law & $p$ & max $|\Delta F|$ & per sample & max $|\Delta F|$ & set-up & per sample & per sample \\
 & & & (ns) & & ($\mu$s) & (ns) & (ns) \\
\hline
\input{tables/trap.tex} 
\hline
\end{tabular}
\end{table*}

\begin{table}
\centering
\caption{\emph{Upper block:} execution time per interior sample (ns) on a single thread of an Intel Core Ultra 5 226V (\texttt{numba} 0.68), reporting the minimum across 15 repetitions (5 for scalar codes). \emph{Lower block:} full-transit speed-up --- defined as the ratio of the per-sample runtime of each baseline method across all in-transit points ($z<1+p$) to that of the hybrid method (interior series on $z\le z_c$ combined with the vectorised closed form on $z_c<z<1+p$) --- evaluated on uniform-cadence chords for $b=0$ and averaged over $b$ uniform in $[0,1+p)$ as in Table~\ref{tab:coverage}. Full-transit timings were measured on an Intel Xeon (2.1\,GHz, AVX-512), where the pure interior speed-up over the vectorised closed form is 9.1--9.6.}
\label{tab:timing}
\footnotesize\setlength{\tabcolsep}{3pt}
\begin{tabular}{lcc}
\hline\hline
Method & $p=0.0092$ & $p=0.1$ \\
\hline
Series, Eq.~(\ref{eq:final}), $M=11$ & 0.82--0.87 & 0.90--0.99 \\
Closed form, vectorised & 10.7--11.5 & 10.7--11.5 \\
Closed form, scalar & 28.3--28.9 & 33.1--33.4 \\
batman (C, quadratic) & 48.8--50.0 & 49.8--51.0 \\
\hline
\multicolumn{3}{l}{\emph{All in-transit samples: speed-up of series + closed form}} \\
\quad vs.\ closed form, vectorised, $b=0$          & 5.9  & 2.5 \\
\quad vs.\ closed form, vectorised, $b$ averaged   & 5.9  & 1.6 \\
\quad vs.\ closed form, scalar, $b=0$              & 10.1 & 5.1 \\
\quad vs.\ closed form, scalar, $b$ averaged       & 10.6 & 3.7 \\
\quad vs.\ batman, $b=0$                           & 20.7 & 9.7 \\
\quad vs.\ batman, $b$ averaged                    & 19.8 & 6.5 \\
\hline
\end{tabular}
\end{table}

\clearpage

\end{appendix}
\end{document}

%% file: tables/inference_grid.tex
Hot Jupiter, quadratic & 7 & 54 & 47 & 7 & 16.1 & 9.2 & 6.9 & 3.4 & 5.2 & 0.08 & 6\,\% & $9\times10^{-9}$ & $7\times10^{-10}$ \\
Hot Jupiter, power-2, $\alpha$ fixed & 6 & 315 & 305 & 11 & 52.8 & 42.9 & 9.9 & 6.0 & 7.1 & 0.02 & 2\,\% & $1\times10^{-6}$ & $7\times10^{-10}$ \\
Hot Jupiter, power-2, $\alpha$ free & 7 & 299 & 290 & 9 & 80.5 & 68.1 & 12.5 & 3.7 & 4.3 & 0.06 & 2\,\% & $2\times10^{-6}$ & $7\times10^{-10}$ \\
Super-Earth, power-2, $\alpha$ fixed & 6 & 386 & 373 & 13 & 84.6 & 71.0 & 13.6 & 4.6 & 5.2 & 0.07 & 2\,\% & $1\times10^{-6}$ & $5\times10^{-10}$ \\
Super-Earth, power-2, $\alpha$ free & 7 & 371 & 358 & 13 & 113.3 & 97.4 & 15.9 & 3.3 & 3.7 & 0.04 & 1\,\% & $2\times10^{-6}$ & $5\times10^{-10}$ \\

%% file: tables/error_bound_binomial.tex
0.0092 & 0.5 & $1.6\times10^{-31}$ & $1.6\times10^{-31}$ & 1.01 \\
0.0092 & 0.8 & $1.6\times10^{-25}$ & $1.6\times10^{-25}$ & 1.04 \\
0.0092 & 0.9 & $6.1\times10^{-22}$ & $6.6\times10^{-22}$ & 1.08 \\
0.0092 & 0.95 & $1.0\times10^{-18}$ & $1.1\times10^{-18}$ & 1.15 \\
0.0092 & 0.99 & $6.2\times10^{-13}$ & $9.9\times10^{-13}$ & 1.60 \\
0.1 & 0.5 & $1.7\times10^{-17}$ & $1.8\times10^{-17}$ & 1.04 \\
0.1 & 0.8 & $1.3\times10^{-12}$ & $1.5\times10^{-12}$ & 1.17 \\
0.1 & 0.9 & $2.9\times10^{-10}$ & $3.9\times10^{-10}$ & 1.34 \\
0.1 & 0.95 & $1.2\times10^{-8}$ & $1.9\times10^{-8}$ & 1.62 \\
0.1 & 0.99 & $7.2\times10^{-7}$ & $2.5\times10^{-6}$ & 3.43 \\
0.2 & 0.5 & $1.6\times10^{-13}$ & $1.7\times10^{-13}$ & 1.06 \\
0.2 & 0.8 & $1.4\times10^{-9}$ & $1.7\times10^{-9}$ & 1.22 \\
0.2 & 0.9 & $6.8\times10^{-8}$ & $9.8\times10^{-8}$ & 1.45 \\
0.2 & 0.95 & $7.3\times10^{-7}$ & $1.4\times10^{-6}$ & 1.87 \\
0.2 & 0.99 & $8.0\times10^{-6}$ & $3.9\times10^{-5}$ & 4.90 \\

%% file: tables/powers.tex
0.5 & 0.0092 & 0.5 & $2.7\times10^{-27}$ & $2.7\times10^{-27}$ & 1.01 \\
0.5 & 0.0092 & 0.9 & $1.4\times10^{-17}$ & $1.5\times10^{-17}$ & 1.08 \\
0.5 & 0.0092 & 0.95 & $2.7\times10^{-14}$ & $3.1\times10^{-14}$ & 1.15 \\
0.5 & 0.1 & 0.5 & $2.4\times10^{-15}$ & $2.5\times10^{-15}$ & 1.04 \\
0.5 & 0.1 & 0.9 & $5.1\times10^{-8}$ & $6.8\times10^{-8}$ & 1.32 \\
0.5 & 0.1 & 0.95 & $2.2\times10^{-6}$ & $3.5\times10^{-6}$ & 1.59 \\
0.6 & 0.0092 & 0.5 & $2.7\times10^{-27}$ & $2.7\times10^{-27}$ & 1.01 \\
0.6 & 0.0092 & 0.9 & $1.3\times10^{-17}$ & $1.4\times10^{-17}$ & 1.08 \\
0.6 & 0.0092 & 0.95 & $2.4\times10^{-14}$ & $2.8\times10^{-14}$ & 1.15 \\
0.6 & 0.1 & 0.5 & $2.4\times10^{-15}$ & $2.5\times10^{-15}$ & 1.04 \\
0.6 & 0.1 & 0.9 & $4.9\times10^{-8}$ & $6.5\times10^{-8}$ & 1.33 \\
0.6 & 0.1 & 0.95 & $2.1\times10^{-6}$ & $3.3\times10^{-6}$ & 1.59 \\
1.5 & 0.0092 & 0.5 & $7.2\times10^{-28}$ & $7.3\times10^{-28}$ & 1.01 \\
1.5 & 0.0092 & 0.9 & $2.0\times10^{-18}$ & $2.1\times10^{-18}$ & 1.08 \\
1.5 & 0.0092 & 0.95 & $2.8\times10^{-15}$ & $3.2\times10^{-15}$ & 1.15 \\
1.5 & 0.1 & 0.5 & $6.7\times10^{-16}$ & $6.9\times10^{-16}$ & 1.04 \\
1.5 & 0.1 & 0.9 & $9.0\times10^{-9}$ & $1.2\times10^{-8}$ & 1.36 \\
1.5 & 0.1 & 0.95 & $3.3\times10^{-7}$ & $5.5\times10^{-7}$ & 1.66 \\
2.5 & 0.0092 & 0.5 & $2.4\times10^{-28}$ & $2.4\times10^{-28}$ & 1.01 \\
2.5 & 0.0092 & 0.9 & $3.4\times10^{-19}$ & $3.6\times10^{-19}$ & 1.08 \\
2.5 & 0.0092 & 0.95 & $3.5\times10^{-16}$ & $4.1\times10^{-16}$ & 1.16 \\
2.5 & 0.1 & 0.5 & $2.3\times10^{-16}$ & $2.4\times10^{-16}$ & 1.05 \\
2.5 & 0.1 & 0.9 & $2.0\times10^{-9}$ & $2.7\times10^{-9}$ & 1.39 \\
2.5 & 0.1 & 0.95 & $6.3\times10^{-8}$ & $1.1\times10^{-7}$ & 1.73 \\

%% file: tables/zcut.tex
$10^{-8}$ & 5 & 0.99908 & 0.99634 & 0.98367 & 0.92395 & 0.79058 & 0.65204 & 0.52190 \\
$10^{-8}$ & 11 & 0.99981 & 0.99913 & 0.99572 & 0.97984 & 0.94277 & 0.89772 & 0.84648 \\
$10^{-8}$ & 21 & 0.99996 & 0.99977 & 0.99865 & 0.99292 & 0.97881 & 0.96060 & 0.93898 \\
$10^{-10}$ & 5 & 0.99411 & 0.98369 & 0.94474 & 0.79643 & 0.55294 & 0.37180 & 0.23362 \\
$10^{-10}$ & 11 & 0.99843 & 0.99576 & 0.98634 & 0.95083 & 0.87846 & 0.79871 & 0.71501 \\
$10^{-10}$ & 21 & 0.99945 & 0.99845 & 0.99492 & 0.98170 & 0.95386 & 0.92094 & 0.88400 \\

%% file: tables/coverage.tex
0.005 & 0.9998 & 0.990 & 0.990 & 0.980 & 0.980 \\
0.0092 & 0.9991 & 0.982 & 0.981 & 0.964 & 0.962 \\
0.02 & 0.9957 & 0.961 & 0.957 & 0.923 & 0.915 \\
0.05 & 0.9798 & 0.905 & 0.887 & 0.819 & 0.786 \\
0.1 & 0.9428 & 0.818 & 0.771 & 0.669 & 0.595 \\
0.15 & 0.8977 & 0.739 & 0.664 & 0.546 & 0.440 \\
0.2 & 0.8465 & 0.667 & 0.564 & 0.444 & 0.318 \\

%% file: tables/trap.tex
square-root & 0.0092 & $<10^{-16}$ & 278 & $<10^{-16}$ & 39 & 54 & 1258 \\
square-root & 0.1 & $1.1\times10^{-16}$ & 267 & $1.1\times10^{-16}$ & 40 & 41 & 1151 \\
square-root & 0.2 & $1.1\times10^{-16}$ & 270 & $5.6\times10^{-16}$ & 40 & 64 & 1133 \\
four-parameter & 0.0092 & $<10^{-16}$ & 246 & $<10^{-16}$ & 51 & 51 & 1594 \\
four-parameter & 0.1 & $1.1\times10^{-16}$ & 304 & $1.1\times10^{-16}$ & 51 & 56 & 1485 \\
four-parameter & 0.2 & $1.1\times10^{-16}$ & 301 & $3.3\times10^{-16}$ & 57 & 98 & 1421 \\
power-2, $\alpha=0.6$ & 0.0092 & $<10^{-16}$ & 189 & $<10^{-16}$ & 38 & 34 & 1092 \\
power-2, $\alpha=0.6$ & 0.1 & $1.1\times10^{-16}$ & 241 & $1.1\times10^{-16}$ & 38 & 35 & 1061 \\
power-2, $\alpha=0.6$ & 0.2 & $1.1\times10^{-16}$ & 240 & $4.4\times10^{-16}$ & 38 & 62 & 1014 \\
power-2, $\alpha=1$ & 0.0092 & $<10^{-16}$ & 171 & $<10^{-16}$ & 38 & 33 & 950 \\
power-2, $\alpha=1$ & 0.1 & $1.1\times10^{-16}$ & 217 & $1.1\times10^{-16}$ & 38 & 34 & 886 \\
power-2, $\alpha=1$ & 0.2 & $1.1\times10^{-16}$ & 223 & $4.4\times10^{-16}$ & 38 & 56 & 867 \\